\RequirePackage[2024-06-01]{latexrelease}
\documentclass[aps,pre,10pt,twocolumn,floatfix,superscriptaddress,showpacs,showkeys]{revtex4-2}
\usepackage{ragged2e}
\usepackage[normalem]{ulem}
\usepackage{booktabs}
\usepackage{microtype}
\usepackage{amsmath}
\usepackage{amssymb}
\usepackage[utf8]{inputenc}
\usepackage[T1]{fontenc}
\usepackage{appendix}
\usepackage{tocbibind} 
\usepackage{subcaption}  
\usepackage{graphicx}
\usepackage{dcolumn}
\usepackage{bm}
\graphicspath{{figs/}}
\usepackage{hyperref}   
\usepackage{parskip}
\usepackage{booktabs}
\usepackage{multirow}
\usepackage{array}
\usepackage{siunitx}
\usepackage[table]{xcolor}
\definecolor{r1a}{gray}{0.92}
\definecolor{r1b}{rgb}{0.88,0.93,1.0}
\definecolor{r1c}{rgb}{1.0,0.94,0.85}
\definecolor{r1d}{rgb}{0.9,0.91,0.80}

\newcommand{\Qm}{$\langle Q\rangle$}
\newcommand{\sQ}{$\sigma_Q$}
\newcommand{\NC}{$N_{\mathrm{C}}$}

\begin{document}


\title{Structural Differences Between Deterministic and Stochastic Sandpile Models: A Network Perspective}

\author{Abbas Shoja-Daliklidash}
\affiliation{Department of Physics, University of Mohaghegh Ardabili, P.O. Box 179, Ardabil, Iran}

\author{Morteza Nattagh-Najafi}%
 \email{morteza.nattagh@gmail.com}
\affiliation{Department of Physics, University of Mohaghegh Ardabili, P.O. Box 179, Ardabil, Iran}%

\author{Alexander Shapoval}%
\affiliation{Faculty of Mathematics and Computer Science, University of Lodz, Lodz, Poland}%


\begin{abstract}
We introduce a network-based framework for characterizing self-organized criticality in the Manna and Bak–Tang–Wiesenfeld (BTW) sandpile models on a two-dimensional square lattice. Avalanche events are classified according to their sizes, ranging from frequent small avalanches to rare extreme events. For each avalanche class, we construct undirected binary networks in which toppled sites are represented by nodes, while links are established through a transfer function that encodes correlations between their toppling activities. The network configuration is governed by an external parameter, $\mathcal{R}=(r_1,r_2)$, where $r_1$ controls the similarity between local activities and $r_2$ determines the connection threshold in the resulting binary network. We then investigate a broad range of structural properties, including degree distributions, community structure, clustering coefficients, betweenness, closeness, and eigenvector centralities, Shannon entropy, and other relevant network measures. For both models, we find that the networks undergo a transition from a dense small-world regime at low values of $r_1$ and $r_2$ to a sparse, modular regime characterized by a well-defined community structure at higher parameter values. The degree distributions are found to be described by superpositions of generalized gamma distributions, whose exponents vary systematically with $\mathcal{R}$. Motivated by this observation, we establish a duality with a thermodynamic system characterized by an anomalous single-particle energy spectrum, in which both the effective temperature and Shannon entropy depend on $\mathcal{R}$. Notably, the internal energy and effective temperature of this thermodynamic dual system decrease with increasing $r_1$. Finally, we demonstrate that assortativity provides a distinguishing metric for identifying the two universality classes associated with the Manna and BTW models.

\end{abstract}

\maketitle


\section{Introduction}

Self-organized criticality (SOC), first introduced by Bak, Tang, and Wiesenfeld (BTW)~\cite{bak1987soc}, describes 
scale-invariant behavior in slowly driven dissipative systems without the need for external parameter fine-tuning. The dynamics of the system are characterized by slow loading and rapid stress redistribution, including occasional stress-release events, with a clear separation between the driving and relaxation time scales. 
SOC has since been recognized as a unifying paradigm for understanding complexity in a wide range of natural systems, including earthquakes~\cite{olami1992earthquake}, forest fires~\cite{drossel1992forest}, solar flares~\cite{lu1991avalanches}, neuronal activity~\cite{PhysRevE.103.032304}, biological and social networks~\cite{dynamics1020011}, natural language~\cite{https://doi.org/10.1155/2017/9212538}, and financial markets~\cite{PhysRevE.92.042814}.

The sandpile model was first proposed as a paradigm of SOC and it is certainly the simplest, and best understood, theoretical model of SOC: it is a non-equilibrium system, driven at a slow steady rate, with local threshold relaxation rules, which shows in the steady state relaxation events in bursts of a wide range of sizes, and long-range spatio-temporal correlations \cite{paoletti2013deterministic, bak1987soc,manna1991two,dhar1990self}. Various isotropic realizations of the sandpile mechanism on a square lattice have been shown to exhibit two distinct universality classes \cite{bhb96,chessa1999,drossel2000, tebaldi1999multifractal}. These classes are represented by the archetypal deterministic and stochastic models, namely the BTW and Manna sandpiles, respectively \cite{bak1987soc,manna1991two, doi:10.1142/S0129183105008412}. The deterministic BTW model~\cite{bak1987soc}, characterized by threshold-driven dynamics on a lattice and power-law distributed avalanche sizes. In contrast, the Manna model~\cite{manna1991two} introduces stochastic redistribution rules, placing it in a different universality class~\cite{lubeck2004universal}. The distinction between deterministic and stochastic sandpile dynamics has been extensively investigated, revealing differences in scaling laws, correlation structures, and predictability \cite{ manna1991two, zhang1989, dickman2003, dhar2006theoretical, markovic2014, yadav2022, mukherjee2023dynamic, sapozhnikov2024, chen2024correlation, shah2025, engsig2025fractals}.\\
While traditional analyses of sandpile models focus primarily on avalanche size distributions, scaling exponents, and critical behavior~\cite{dhar1990self, christensen2005complexity}, recent advances in complex network theory~\cite{albert2002statistical, newman2010networks} offer powerful tools to characterize higher-order structural correlations emerging from dynamical systems. Complex networks have been successfully employed to uncover hidden structures in time series~\cite{lacasa2008visibility}, spatially extended systems, and phase transitions~\cite{dorogovtsev2008critical}.

In recent years, mapping dynamical processes to network representations has proposed a new perspective for describing complex systems~\cite{Zou2019}. Such mappings allow one to translate spatiotemporal correlations into graph-theoretic structures, enabling the use of centrality measures, community detection, and spectral properties to characterize dynamical regimes. Network-based approaches have been applied to turbulence, climate systems, and synchronization phenomena, revealing structural precursors of critical transitions. Despite extensive research on SOC systems, a systematic network-theoretic characterization of sandpile dynamics across avalanche scales remains underexplored. In particular, the structural differences between deterministic and stochastic sandpiles, not yet fully understood, can be viewed through the lens of complex networks.

In this work, we address this gap by constructing similarity-based networks from avalanche observables of both the BTW and Manna models. We numerically simulate the two sandpile dynamics on a two-dimensional $128\times128$ lattice and organize avalanche events into ten binning levels with progressively increasing size thresholds. This construction allows us to investigate how the inclusion of increasingly large and rare avalanches affects the emergent network structure. A parameterized transfer function, characterized by $\mathcal{R}=(r_1,r_2)$, is used to quantify the similarity between toppled sites and to construct the corresponding weighted adjacency matrices, which are subsequently thresholded to obtain unweighted, undirected networks. We systematically characterize these networks through their local and global structural properties, including degree distributions, community organization, shortest-path structure, Shannon entropy, and several centrality and correlation measures. Particular attention is given to the comparison between the deterministic BTW and stochastic Manna dynamics, allowing us to identify network-level signatures associated with their distinct toppling rules. In addition, we establish an effective equilibrium interpretation of the resulting degree distribution, providing a thermodynamic perspective on the emergent network structure. The resulting framework provides a connection between avalanche dynamics, statistical physics, and network science, in which collective features of self-organized critical systems can be characterized through emergent connectivity patterns. Beyond the present sandpile models, this approach may provide a general framework for extracting and analyzing network structures from correlated events in other driven non-equilibrium systems.

The paper is organized as follows. Section~\ref{sec:mapping} describes the construction of the avalanche-induced networks. Section~\ref{sec:aims_findings} outlines the main objectives and findings of this study. Section~\ref{sec:graph_structure} examines the graph structure, focusing on community organization and average shortest-path length. The subsequent sections investigate the degree distribution (Section~\ref{sec:degree_distribution}), betweenness centrality (Section~\ref{sec:betweenness}), clustering coefficient  Section~\ref{sec:clustering}), and assortativity (Section~\ref{sec:assortativity}). Section~\ref{sec:entropy} is devoted to the Shannon entropy associated with degree centrality, while Section~\ref{sec:dul_system} presents the mapping to a dual thermodynamic system and examines its thermodynamic properties. Finally, Section~\ref{sec:conclusions} summarizes the main findings and conclusions of the study.The paper is organized as follows. Section~\ref{sec:mapping} describes the construction of the avalanche-induced networks. Section~\ref{sec:aims_findings} outlines the main objectives and findings of this study. Section~\ref{sec:graph_structure} examines the graph structure, focusing on community organization and average shortest-path length. The subsequent sections investigate the degree distribution  Section~\ref{sec:degree_distribution}), betweenness centrality (Section~\ref{sec:betweenness}), clustering coefficient  Section~\ref{sec:clustering}), and assortativity (Section~\ref{sec:assortativity}). Section~\ref{sec:entropy} is devoted to the Shannon entropy associated with degree centrality, while Section~\ref{sec:dul_system} presents the mapping to a dual thermodynamic system and examines its thermodynamic properties. Finally, Section~\ref{sec:conclusions} summarizes the main findings and conclusions of the study.

\section{Mapping to Complex Networks}\label{sec:mapping}
Following the Ref.~\cite{Shoja-Daliklidash_2026}, we map each recorded avalanche to a complex network representation in order to investigate the structural organization of avalanche dynamics. We briefly summarize the construction adapted to the present study.

Avalanches are classified into ten binning levels according to their size, ranging from frequent small events to rare large avalanches. For each avalanche within a given bin, we consider a graph $G_A(V,\mathcal{E})$, where the nodes $v_i\in V$ are the local events (spatial Euclidean points included in the avalanche), and $e_{ij}\in \mathcal{E}$ is a connection between nodes $i$ and $j$ (no self-connections). Note that each single avalanche is represented by a network $G_A(V,\mathcal{E})$. A weighted adjacency matrix is first constructed using the following weight function. The avalanches are generated on a two-dimensional square $L\times L$. \(W_{ij}\) represents the weight assigned to the connection between nodes \(i\) and \(j\), and \(W=\{W_{ij}\}\) denotes the corresponding weighted adjacency matrix:
\begin{equation}
W_{ij} =
\log\left(\frac{L}{d_{ij}}\right)
\cdot
\exp\left(-r_{1}\frac{|s_i-s_j|}{s_{\mathrm{max}}}\right),
\label{eq:Mapping_Network}
\end{equation}
where \(d_{ij}\) denotes the Manhattan distance between sites \(i\) and \(j\) on the original lattice, \(s_i\) is the local size i.e. the number of topplings of avalanche in the site $i$ during a single avalanche, and \(s_{\mathrm{max}}\) is the maximum number of topplings recorded among all sites involved in that avalanche. While the first (logarithmic) term represents logarithmic spatial correlation associated with the Green's function of sandpile dynamics~\cite{dhar1990self}, the similarity of nodes is expressed by the second (exponential) term, as a part of correlation between two nodes, suppressing connections between sites with significantly different activity levels. The parameter \(r_1\) controls the sensitivity of the connection strength to differences in toppling activity.\\
To construct a binary network, the weighted matrix is subjected to a filtration procedure using the threshold
\begin{equation}
W_{th}(r_2) = r_2 \cdot w_{\text{max}} + (1 - r_2) \cdot w_{\text{avg}},
\label{Eq:threshold}
\end{equation}
where $r_2$ is a new parameter, $w_{\text{max}}=\text{max }{w_{ij}}$ is the maximum edge weight, and $w_{\text{avg}}$ is the average edge weight. A binary graph is constructed by establishing an edge between nodes $i$ and $j$ if $W_{ij} \geq W_{th}(r_2)$.\\

Throughout the paper, networks are parameterized by the pair $\mathcal{R}=(r_1,r_2)$. By systematically varying $\mathcal{R}$ across all binning levels, we analyze how the internal structure of avalanches evolves under controlled sparsification.

\section{Exposition of results}\label{sec:aims_findings}
\begin{figure*}[!ht]
	\centering 
	\begin{subfigure}[b]{0.24\textwidth}
		\centering 
		\includegraphics[width=\textwidth]{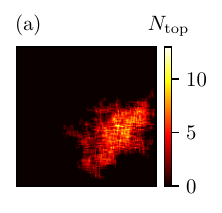}
	\end{subfigure} 
	\begin{subfigure}[b]{0.735\textwidth} 
		\centering 
		\includegraphics[width=\textwidth]{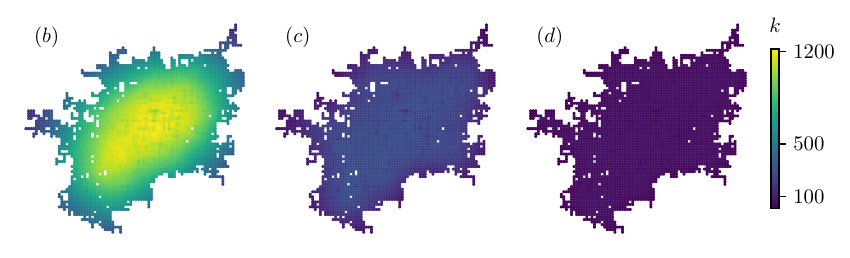} 
	\end{subfigure} 
	\par\bigskip 
	\begin{subfigure}[b]{0.225\textwidth} 
		\centering \includegraphics[width=\textwidth]{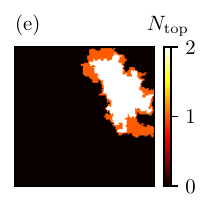} 
	\end{subfigure} 
	\begin{subfigure}[b]{0.735\textwidth} 
		\centering \includegraphics[width=\textwidth]{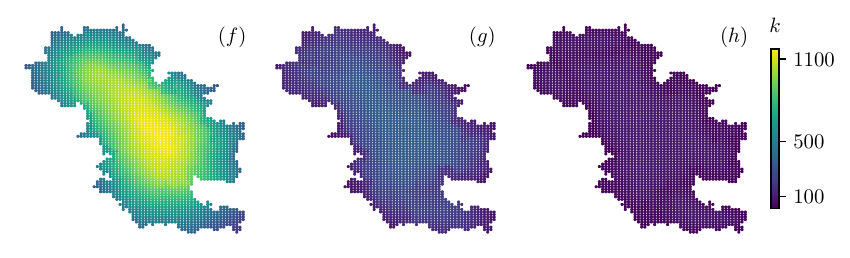} 
	\end{subfigure} 
    \caption{\justifying Representative avalanche configurations and their corresponding networks for the Manna (top row) and BTW (bottom row) models. Panels (a) and (e) show single avalanche configurations on a $128\times128$ lattice with avalanche sizes $s=10\,906$ and $s=4\,841$, respectively. The color bar labeled $N_{\mathrm{top}}$ denotes the number of topplings at each lattice site during the avalanche. Panels (b)--(d) present the networks constructed from the avalanche in panel (a), each containing $N=3\,347$ nodes, for $\mathcal{R}=(0.1,\,0.1)$, $(0.3,\,0.3)$, and $(0.5,\,0.5)$, with total edge $m=1\,367\,971$, $390\,454$, and $95\,996$, respectively. Panels (f)--(h) show the networks constructed from the avalanche in panel (e), each containing $N=3\,016$ nodes, for $\mathcal{R}=(0.1,\,0.1)$, $(0.3,\,0.3)$, and $(0.5,\,0.5)$, with total edge $m=1\,176\,647$, $361\,325$, and $107\,718$, respectively. In the network panels, node colors represent the node degree $k$, as indicated by the corresponding color bar. Node positions correspond exactly to the spatial coordinates of the underlying lattice sites in the toppling matrix, stored as a \texttt{graph-tool} vertex property map named \texttt{pos}, rather than being computed by a force-directed layout algorithm. Networks were constructed and visualized using the \texttt{graph-tool} Python library together with \texttt{matplotlib}, with all nodes drawn at a uniform size and for good visualize edges remove from graphs.}
	\label{fig:graph1} 
\end{figure*}

\begin{figure*}[!ht]
	\centering
	\begin{subfigure}[b]{0.24\textwidth}
		\centering
		\includegraphics[width=\linewidth]{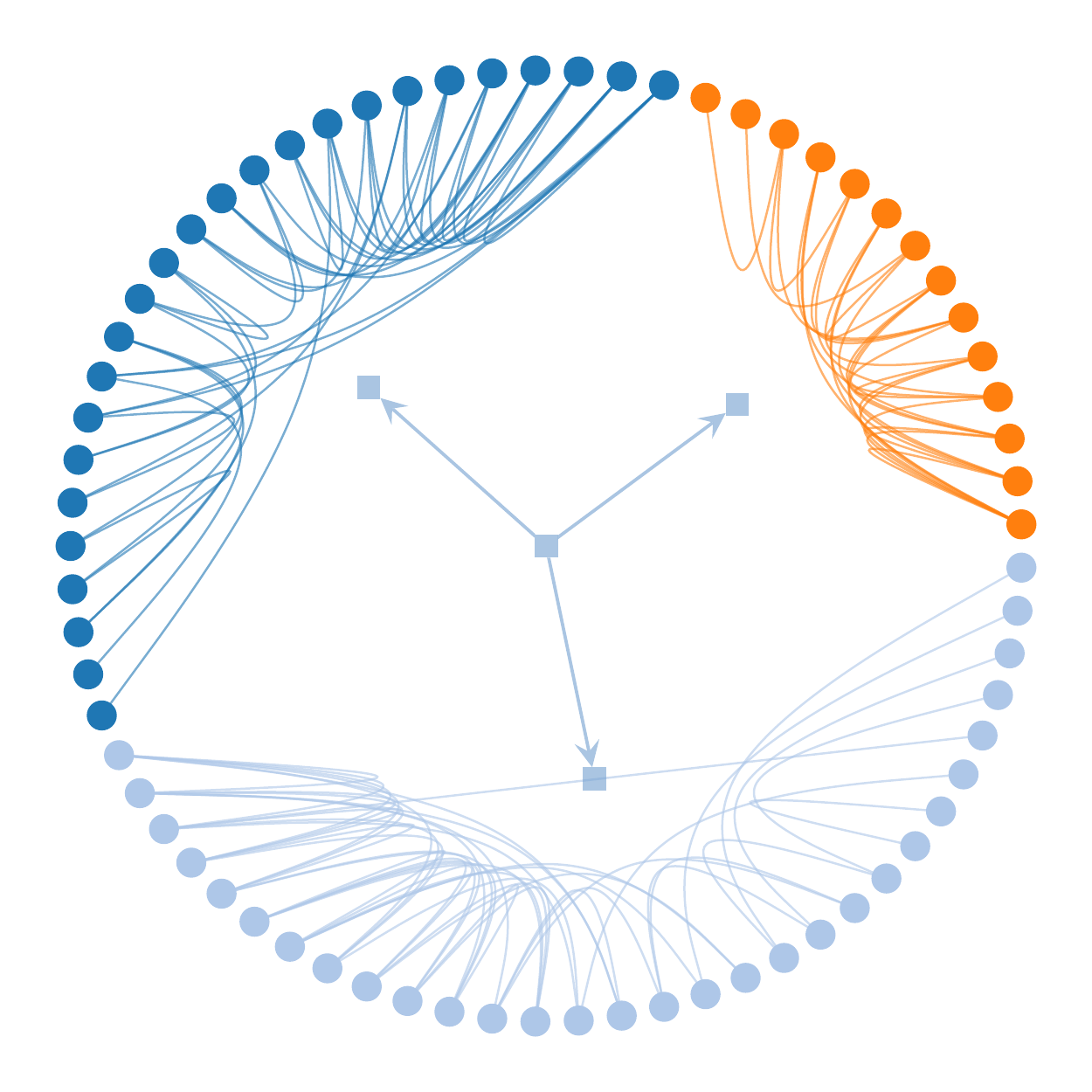}
		\caption{$N_3=70$, Manna}
	\end{subfigure}
	\hfill
	\begin{subfigure}[b]{0.24\textwidth}
		\centering
		\includegraphics[width=\linewidth]{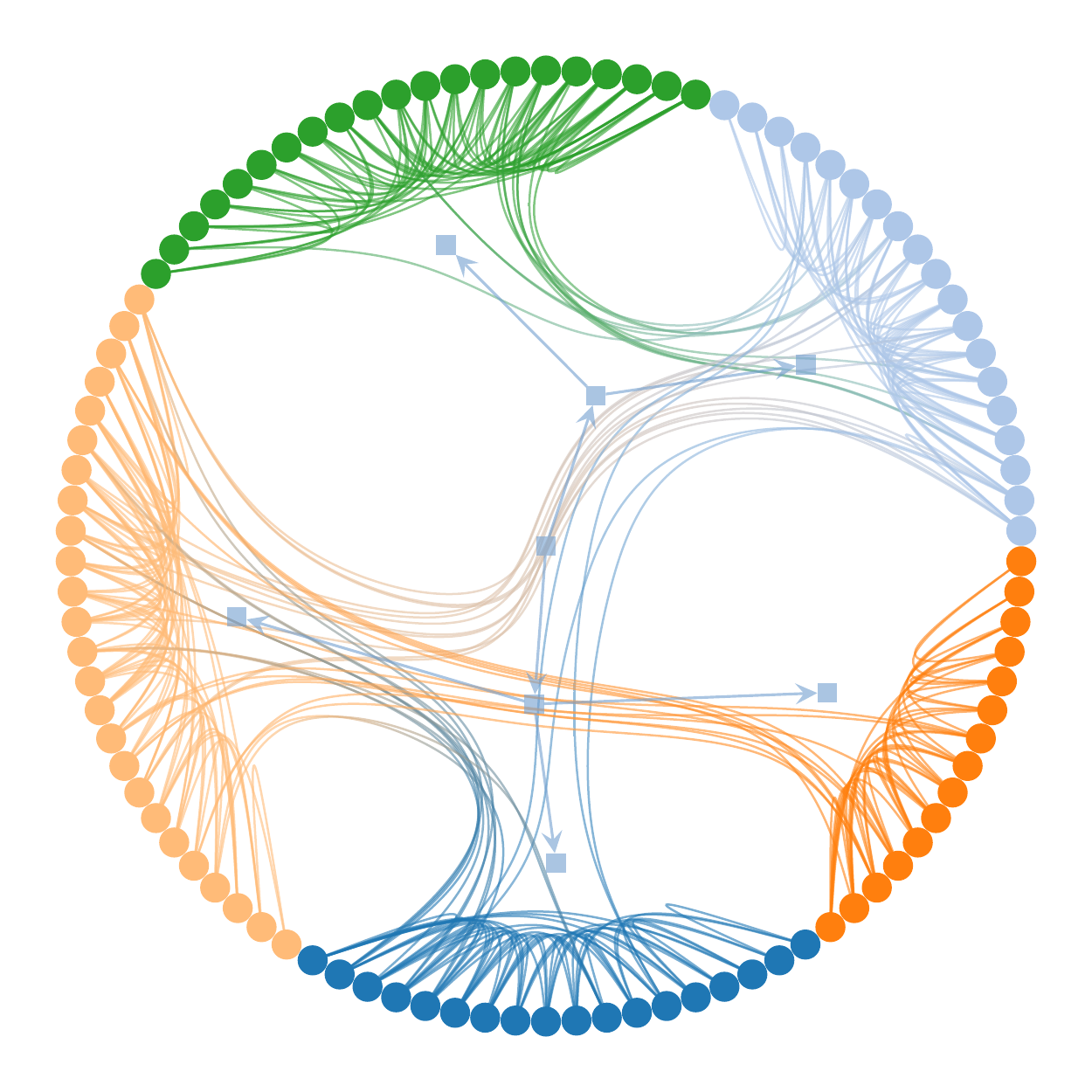}
		\caption{$N_3=94$, BTW}
	\end{subfigure}
	\hfill
	\begin{subfigure}[b]{0.24\textwidth}
		\centering
		\includegraphics[width=\linewidth]{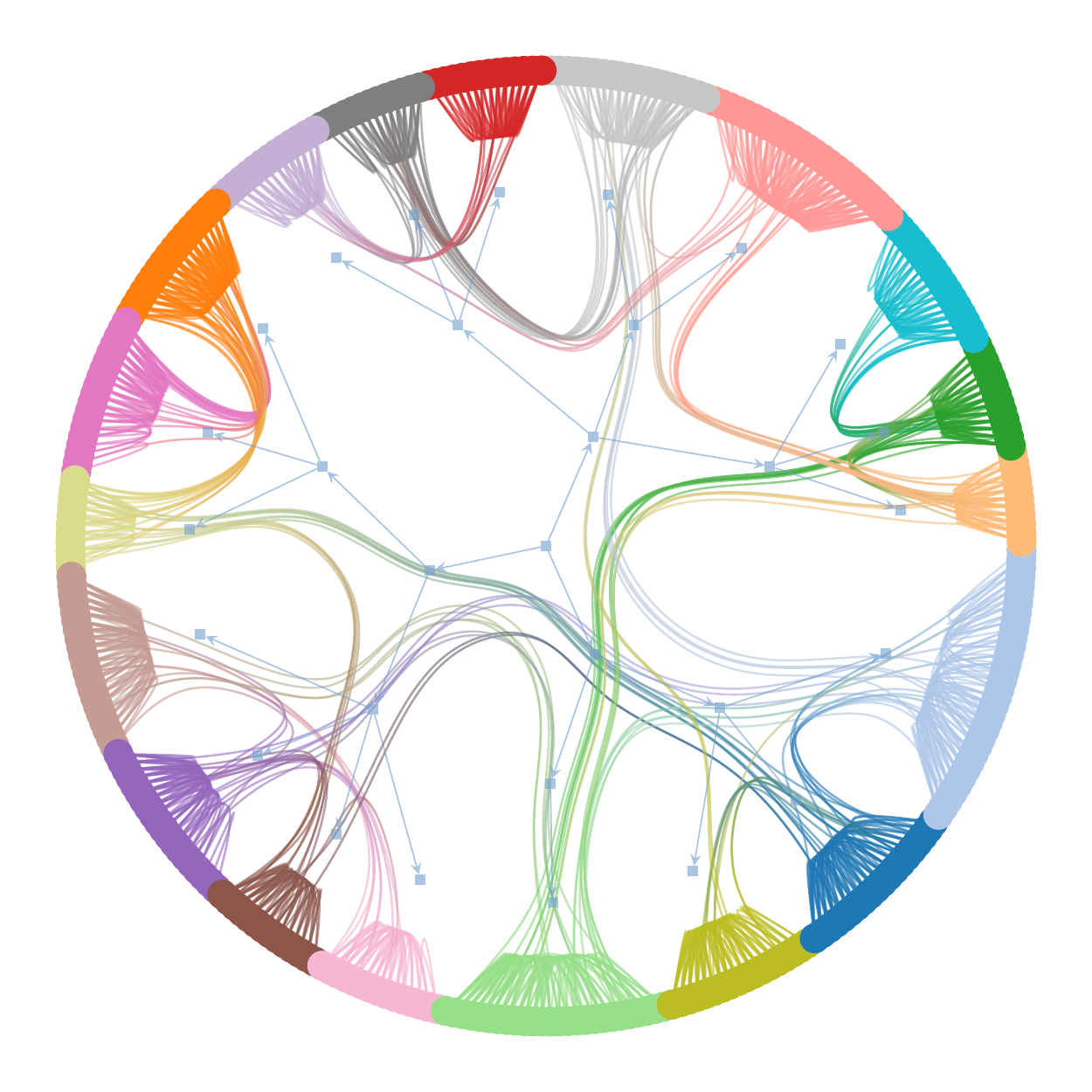}
		\caption{$N_5=335$, Manna}
	\end{subfigure}
	\hfill
	\begin{subfigure}[b]{0.24\textwidth}
		\centering
		\includegraphics[width=\linewidth]{images/graph/N5_r1_0.7_r2_0.7_BTW1.pdf}
		\caption{$N_5=524$, BTW}
	\end{subfigure}
	
	\vspace{0.8em}
	\begin{subfigure}[b]{0.24\textwidth}
		\centering
		\includegraphics[width=\linewidth]{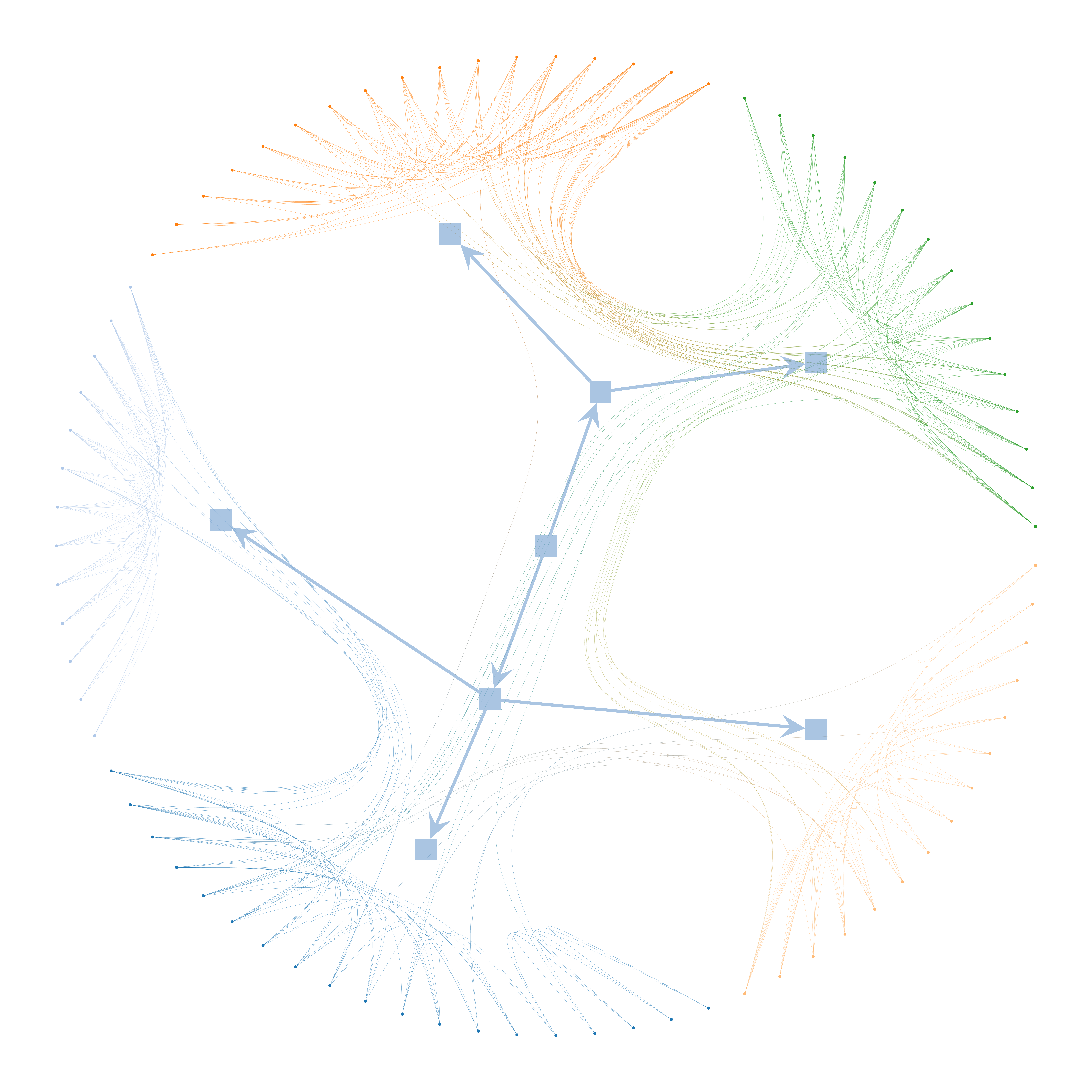}
		\caption{Network, Manna}
	\end{subfigure}
	\hfill
	\begin{subfigure}[b]{0.24\textwidth}
		\centering
		\includegraphics[width=\linewidth]{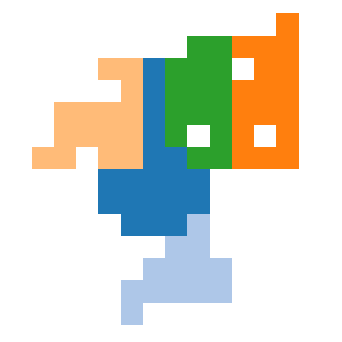}
		\caption{Lattice, Manna}
	\end{subfigure}
	\hfill
	\begin{subfigure}[b]{0.24\textwidth}
		\centering
		\includegraphics[width=\linewidth]{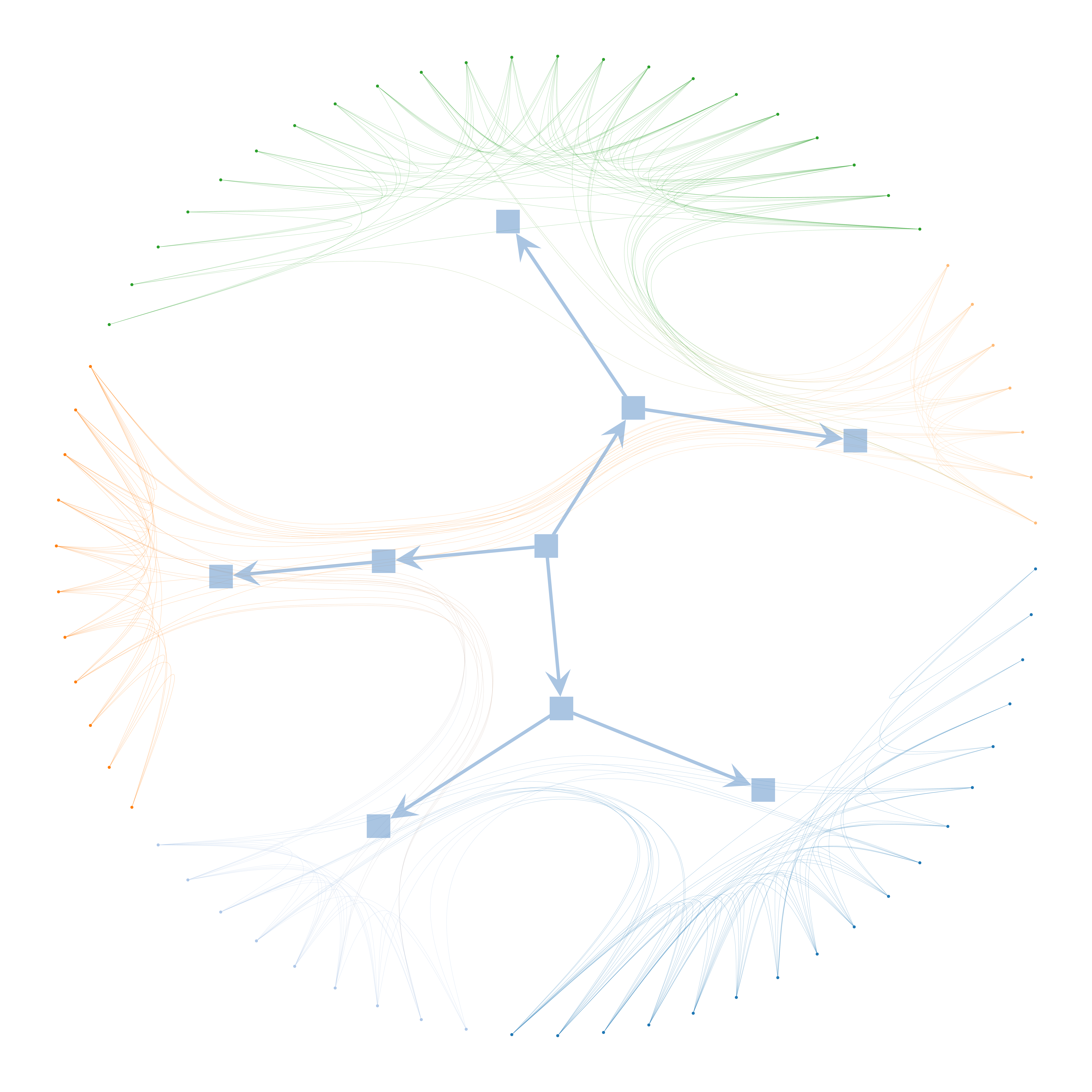}
		\caption{Network, BTW}
	\end{subfigure}
	\hfill
	\begin{subfigure}[b]{0.24\textwidth}
		\centering
		\includegraphics[width=\linewidth]{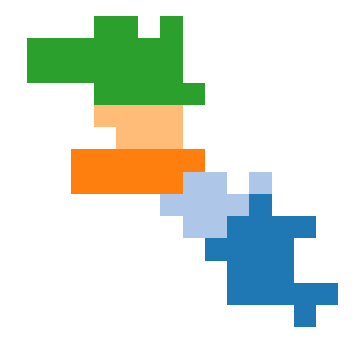}
		\caption{Lattice, BTW}
	\end{subfigure}
	
	\vspace{0.8em}
	\begin{subfigure}[b]{0.95\textwidth}
		\centering
		\includegraphics[width=\linewidth]{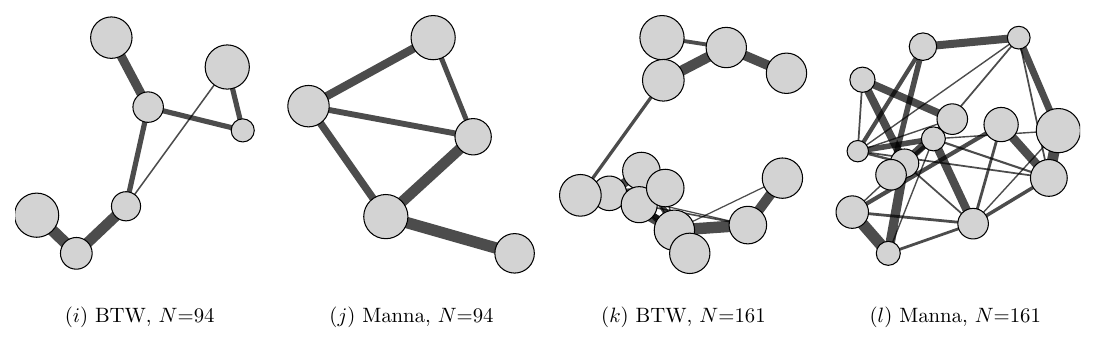}
	\end{subfigure}
	\caption{\justifying
		Community structure of avalanche-induced networks in the Manna and BTW models. 
		Panels (a)--(d) show representative community graphs inferred using the degree-corrected nested stochastic block model (nested DCSBM), where node colors correspond to the finest hierarchy level ($l=0$) for binning levels $N_3$ and $N_5$ under the sparse regime $\mathcal{R}=(0.7,0.7)$. 
		Panels (e)--(h) compare the detected communities with their corresponding spatial toppling lattices for $N_3$ at $\mathcal{R}=(0.5,0.5)$, illustrating the direct mapping between network communities and spatial avalanche patterns. 
		Panels (i)--(l) present the coarse-grained community meta-graphs derived from the finest level ($l=0$) of the nested DCSBM for $\mathcal{R}=(0.5,0.5)$ in both models. Each meta-node represents a detected community with its area proportional to the community size (vertex count), while edge thickness indicates the volume of inter-community connections.
	}
	\label{fig:Community_all}
\end{figure*}

Representative avalanches and their corresponding networks are shown
in Fig.~\ref{fig:graph1}. We characterize the resulting network structure through the degree
distribution, which is accurately described by the functional form
given in Eq.~\ref{Eq:pk}; the corresponding fitting parameters are
summarized in Table~\ref{tab:degree_fit_parameters}. The community
structure and its coarse-grained organization are subsequently examined
using community detection and meta-graph representations
(Figs.~\ref{fig:Community_all} and \ref{fig:Number_Community_N}).
The global connectivity is further investigated through the average
shortest-path length, where dense and sparse regimes are identified
from the dependence of the number of links on network size for different
values of $\mathcal{R}=(r_1,r_2)$ in Sec.~\ref{sec:ASPL}. We also
develop an effective equilibrium interpretation of the degree
distribution, leading to a dual thermodynamic description based on an
anomalous energy spectrum in Sec.~\ref{sec:dul_system}. Table~\ref{tab:main_results}
summarizes the principal definitions, scaling relations, and
observed structural characteristics.

Finally, we examine additional structural characteristics through the
Shannon entropy (Sec.~\ref{sec:entropy}), betweenness centrality
(Sec.~\ref{sec:betweenness}), closeness centrality
(Sec.~\ref{SEC:closeness}), assortativity
(Sec.~\ref{sec:assortativity}), and eigenvector centrality
(Sec.~\ref{SEC:eigenvector}). While the Manna and BTW networks display
similar trends in several global topological measures, their
degree--degree correlations exhibit a pronounced difference,
particularly in the sparse regime and in their dependence on network
size. This distinction reflects the different stochastic and
deterministic toppling mechanisms underlying the Manna and BTW models,
respectively.

\section{Graph Structure}\label{sec:graph_structure}
At the network level, the graph structure provides a representation of the spatial and dynamical organization of the avalanche activity. Each network encodes the set of sites involved in an avalanche as vertices, while the links quantify the similarity or effective interaction between pairs of active sites according to the prescribed mapping function. Consequently, the resulting topology reflects both the spatial distribution of avalanche activity and the correlations introduced by the network-construction procedure. Changes in the control parameters can therefore modify the connectivity pattern without necessarily changing the set of active sites, allowing the effects of connectivity and network size to be considered separately. In the following, we first illustrate this construction through representative avalanche configurations and their corresponding graphs, and then examine how their basic structural characteristics vary with the model parameters and avalanche binning.

In the simulations $r_1$ takes the values \(0.1\), \(0.3\), \(0.5\), \(0.7\), and \(0.9\), and $r_2=0.1$, $0.3$, $0.5$, $0.7$, and $0.9$ and $L$ is considered to be 128. We first examine the structure of the networks constructed from avalanche
configurations. Figure~\ref{fig:graph1} illustrates representative
examples for the Manna and BTW models. The top row corresponds to the
Manna model, while the bottom row shows the corresponding results for
the BTW model. Panels (a) and (e) display individual avalanche configurations on a $128\times128$ lattice, corresponding to the $N_7$ binning level, with avalanche sizes of $s=10,906$ and $s=4,841$, respectively. The color of each lattice site
indicates the number of topplings, $N_{\mathrm{top}}$, during the
avalanche.
	
The toppled sites are subsequently mapped onto network nodes, while the
pairwise connectivity is determined by the transfer function in
Eq.~\ref{eq:Mapping_Network} and the thresholding procedure in
Eq.~\ref{Eq:threshold}. For the Manna avalanche shown in panel (a), the
resulting networks contain $N=3\,347$ nodes for all three values of the
control parameters considered. As $\mathcal{R}$ increases from
$(0.1,0.1)$ to $(0.5,0.5)$, the total number of links decreases from
$1\,367\,971$ to $95\,996$. A similar trend is observed for the BTW
avalanche shown in panel (e), where the corresponding networks contain
$N=3\,016$ nodes and the number of links decreases from
$1\,176\,647$ to $107\,718$ as $\mathcal{R}$ changes from
$(0.1,0.1)$ to $(0.5,0.5)$. Thus, while the set of avalanche-active
sites determines the network size, the control parameters primarily
regulate the density of connections between these nodes. The node
colors in panels (b)--(d) and (f)--(h) represent the corresponding node
degree $k$, providing a direct visualization of the heterogeneity of
connectivity within the networks.

The network size increases systematically with avalanche binning in both models. For example, under the sparse regime $\mathcal{R}=(0.7,0.7)$, the average network sizes for the Manna model at $N_4$, $N_7$, and $N_{10}$ are $155$, $1\,472$, and $10\,032$, respectively, while the corresponding values for the BTW model are $221$, $2\,880$, and $11\,560$. Under the dense regime $\mathcal{R}=(0.1,0.1)$, the corresponding network sizes are $161$, $1\,478$, and $9\,810$ for the Manna model, and $221$, $2\,880$, and $11\,571$ for the BTW model. For a given model and binning level, the network size is therefore nearly independent of the regime, whereas the number of links changes substantially with $\mathcal{R}$. This separation between network size and connectivity is important for the analysis that follows, since it allows the effects of the control parameters on network topology to be examined without a substantial change in the number of network nodes. Moreover, the number of topplings at individual sites differs substantially between the two models. As illustrated in Fig.~\ref{fig:graph1}, the maximum number of topplings at a site reaches approximately $2$ in the BTW avalanche, whereas it reaches approximately $13$ in the Manna avalanche. This difference in the local toppling activity leads to distinct spatial activity patterns and, consequently, contributes to differences in the connectivity structure of the resulting networks.

\subsection{Community Structure}\label{sec:community}
Community structure provides a useful description of the mesoscopic organization of complex networks by identifying groups of nodes that are more strongly connected to one another than to the rest of the network~\cite{newman2006modularity}. In the present framework, communities reflect the collective organization of avalanche-induced connectivity and therefore provide information beyond the local degree statistics. Since the network nodes correspond to toppled sites, the detected communities can also be compared directly with the spatial organization of avalanche activity on the underlying lattice. Both the Manna and BTW models exhibit self-organized criticality, but their microscopic toppling dynamics are fundamentally different: the Manna model incorporates stochastic redistribution rules, whereas the BTW model evolves deterministically~\cite{bak1987soc,manna1991two}. Consequently, although both models generate scale-invariant avalanche dynamics, their spatial activity patterns and the resulting network connectivity can differ. We therefore use community structure to examine whether these differences in the underlying avalanche dynamics leave identifiable signatures in the emergent networks.

Figure~\ref{fig:Community_all} shows representative community structures for both models, obtained at different avalanche-binning levels (corresponding to varying network sizes) and for selected values of $\mathcal{R} = (r_1, r_2)$. Panels (a)--(d) show community partitions obtained from the degree-corrected nested stochastic block model (nested DCSBM~\cite{Peixoto2014}) for the sparse regime, $\mathcal{R}=(0.7,0.7)$. The degree-correction term accounts for heterogeneity in node degrees, allowing nodes within the same community to have different connectivity levels without attributing these differences solely to community membership. The nested formulation further organizes communities into a hierarchy of groups, enabling the detection of modular structure at multiple scales without requiring the number of communities to be specified in advance~\cite{KarrerNewman2011,Peixoto2014,Peixoto2017}. The Manna and BTW networks exhibit similar community structures and comparable modular organization, characterized by relatively dense connectivity among nodes within the same community and weaker connectivity between different communities. The correspondence between network communities and the underlying avalanche dynamics is further illustrated in panels (e)--(h) of Fig.~\ref{fig:Community_all}. The detected communities are compared with the spatial toppling patterns for $N_3$ at $\mathcal{R}=(0.5,0.5)$. Although the Manna model exhibits a more localized and spatially concentrated avalanche activity than the BTW model, the resulting community structures remain broadly similar, indicating that the network mapping captures common structural features of the avalanche dynamics in both models. The coarse-grained organization of the detected communities is shown by the corresponding meta-graphs in panels (i)--(l). Each meta-node represents a community, while its size reflects the number of vertices in that community and the thickness of the links represents the volume of connections between communities. These meta-graphs provide a compact representation of the mesoscopic organization and reveal how strongly the detected modules are integrated with one another.

\begin{figure}[!ht]
	\centering
	
	\begin{subfigure}[b]{1\columnwidth}
		\centering
		\includegraphics[width=\linewidth]{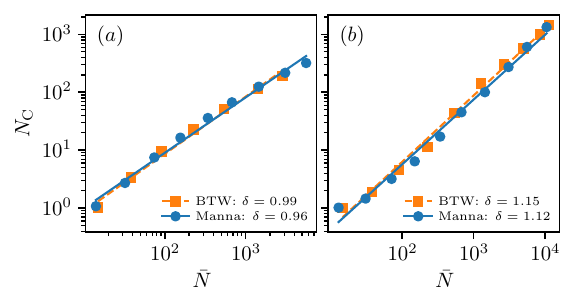}
	\end{subfigure}
	
	\caption{\justifying
		Number of communities, $N_{\mathrm{C}}$, as a function of the average network size, $\bar{N}$, for the Manna and BTW models. Panels (a) and (b) correspond to the dense regime $\mathcal{R}=(0.1,0.1)$ and the sparse regime $\mathcal{R}=(0.7,0.7)$, respectively.}
	\label{fig:Number_Community_N}
\end{figure}

As shown in figure ~\ref{fig:Number_Community_N}, the community structure of the avalanche-induced networks generated by the Manna and BTW models exhibits an approximate power-law scaling with network size, \(N_{\mathrm C}\propto N^\delta\). In the dense regime ($\mathcal{R}=(0.1, 0.1)$, panel $(a)$), the fitted exponent is close to unity (\(\delta\simeq0.96\) for Manna and \(\delta\simeq0.99\) for BTW), whereas in the sparse regime ($\mathcal{R}=(0.7, 0.7)$, panel $(b)$) it exceeds unity (\(\delta\simeq1.12\) and \(1.15\), respectively). The larger exponent in the sparse regime, together with the observed larger number of communities, indicates a stronger fragmentation of the networks into smaller modules as their size increases. This behavior is consistent with a more pronounced modular organization, in which the network is partitioned
into relatively distinct communities. In contrast, although the dense networks also retain a modular structure, their smaller number of communities indicates a comparatively less fragmented organization, with communities that are more strongly integrated into the overall network. Taken together, these observations suggest that the sparse networks exhibit a more pronounced community-based organization, whereas the dense networks retain a modular structure with a comparatively weaker degree of community separation. The near-linear scaling of $N_{\mathrm C}$ in the dense regime is also reminiscent of modular constructions such as caveman graphs, in which the number of modules grows approximately proportionally to the network size~\cite{Vazquez2026}. However, the larger effective exponents observed in the sparse regime should be interpreted as finite-size scaling behavior, since $N_{\mathrm C}$ cannot grow faster than $N$ asymptotically. More generally, the exponents reported for real-world networks by Vazquez are typically between $1/2$ and $2/3$, while self-similar fractal networks provide a reference case with an exponent of $1/2$~\cite{Vazquez2026}. The distinct scaling observed here therefore points to a different community-growth behavior in the avalanche-induced networks.

The strength of the community structure is quantified by the modularity \(Q\). Table~\ref{tab:modularity} reports \(Q\) and the number of communities \(N_{\mathrm C}\) for the full networks (\(N=1010\) for BTW and \(N=1629\) for Manna) over the whole \((r_1,r_2)\) grid. In all cases \(Q>0\), so the partitions are more modular than expected for a random null model. The modularity is controlled mainly by \(r_2\). In the dense regime, \(\mathcal{R}=(0.1,0.1)\), \(Q\) is of the order of \(10^{-2}\) (\(Q\simeq0.03\) for BTW and \(0.02\) for Manna), indicating weakly separated modules. As \(r_2\) increases, \(Q\) grows by about an order of magnitude and reaches \(Q\simeq0.43\) (BTW) and \(0.62\) (Manna) in the sparse regime \(\mathcal{R}=(0.7,0.7)\). Values above roughly \(0.3\) are commonly taken as a sign of pronounced community structure~\cite{ClausetNewmanMoore2004}, so the sparse networks are clearly modular. The dependence on \(r_1\) is weak for small \(r_2\) and for the BTW model at all \(r_2\); the main exception is the Manna model at \(r_2=0.7\), where \(Q\) increases from \(0.39\) to \(0.62\) as \(r_1\) goes from \(0.1\) to \(0.7\). The number of communities at fixed \(N\) is not monotonic in \(r_2\): it increases from \(r_2=0.1\) to \(r_2=0.5\) and then saturates or decreases at \(r_2=0.7\), most clearly for the Manna model, where it falls from \(188\) to \(116\) with increasing \(r_1\). Hence, at the largest \(r_2\), the high modularity reflects fewer but well-separated communities rather than a larger number of them. Both models show the same qualitative trends.

\begin{table}[t]
\centering
\small
\setlength{\tabcolsep}{4pt}
\caption{Mean modularity ($\langle Q\rangle$), its standard deviation
($\sigma_Q$), and number of communities ($N_{\mathrm C}$) for the
BTW (\(N=5423\)) and Manna (\(N=5481\)) networks as functions of $r_1$ and $r_2$.}
\label{tab:modularity}
\begin{tabular}{
  c c
  S[table-format=1.3] S[table-format=1.3] S[table-format=3.0]
  S[table-format=1.3] S[table-format=1.3] S[table-format=3.0]
}
\toprule
& & \multicolumn{3}{c}{BTW} & \multicolumn{3}{c}{Manna} \\
\cmidrule(lr){3-5}\cmidrule(lr){6-8}
{$r_1$} & {$r_2$}
& {\Qm} & {\sQ} & {\NC}
& {\Qm} & {\sQ} & {\NC} \\
\midrule
\multirow{4}{*}{0.1}
 & 0.1 & 0.010 & 0.002 & 328 & 0.011 & 0.001 & 329 \\
 & 0.3 & 0.025 & 0.003 & 541 & 0.026 & 0.003 & 572 \\
 & 0.5 & 0.073 & 0.009 & 699 & 0.081 & 0.008 & 726 \\
 & 0.7 & 0.289 & 0.031 & 680 & 0.334 & 0.027 & 714 \\
\midrule
\multirow{4}{*}{0.3}
 & 0.1 & 0.011 & 0.002 & 324 & 0.012 & 0.001 & 319 \\
 & 0.3 & 0.026 & 0.004 & 532 & 0.028 & 0.003 & 575 \\
 & 0.5 & 0.076 & 0.009 & 697 & 0.089 & 0.010 & 737 \\
 & 0.7 & 0.302 & 0.038 & 665 & 0.356 & 0.022 & 715 \\
\midrule
\multirow{4}{*}{0.5}
 & 0.1 & 0.011 & 0.002 & 333 & 0.013 & 0.001 & 328 \\
 & 0.3 & 0.026 & 0.005 & 548 & 0.030 & 0.003 & 567 \\
 & 0.5 & 0.080 & 0.012 & 679 & 0.095 & 0.010 & 737 \\
 & 0.7 & 0.308 & 0.032 & 644 & 0.399 & 0.028 & 661 \\
\midrule
\multirow{4}{*}{0.7}
 & 0.1 & 0.012 & 0.002 & 324 & 0.013 & 0.001 & 329 \\
 & 0.3 & 0.028 & 0.005 & 537 & 0.032 & 0.003 & 579 \\
 & 0.5 & 0.082 & 0.011 & 669 & 0.105 & 0.010 & 729 \\
 & 0.7 & 0.315 & 0.040 & 619 & 0.440 & 0.032 & 605 \\
\bottomrule
\end{tabular}
\end{table}

\subsection{Average Shortest Path}\label{sec:ASPL}
The average shortest path length is used to characterize the global connectivity and communication efficiency of the avalanche-induced networks~\cite{newman2010networks}. For a network containing $N$ nodes, the average shortest path length is defined as
\begin{equation}
ASP =
\frac{1}{N(N-1)}
\sum_{i\neq j} d_{ij}^{\mathrm{sp}},
\label{eq:average_shortest_path}
\end{equation}
where $d_{ij}^{\mathrm{sp}}$ denotes the shortest path length between nodes $i$ and $j$, and $N$ represents the number of nodes in the network, corresponding to the number of distinct lattice sites that topple during the avalanche.

\begin{figure}[!ht]
    \centering
    \includegraphics[width=\linewidth]{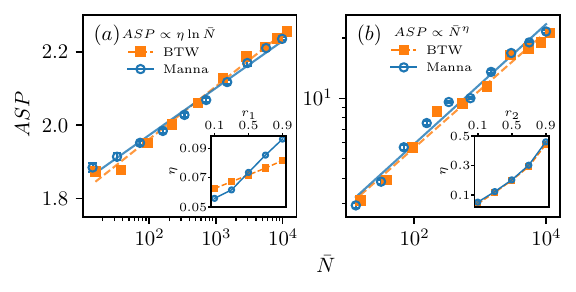}
    \caption{\justifying Average shortest path (ASP) across different network sizes ($N_1$ to $N_{10}$) for the Manna and BTW models under (a) the dense regime $\mathcal{R}=(0.1,0.1)$ and (b) the sparse regime $\mathcal{R}=(0.7,0.7)$. Error bars represent the standard error of the mean (SEM), calculated as the standard deviation divided by the square root of the number of independent realizations.}
    \label{fig:ASP_N}
\end{figure}

As shown in Fig.~\ref{fig:ASP_N}, the average shortest-path length (ASP) exhibits distinct scaling behaviors depending on the control parameters \(r_1\) and \(r_2\). In the dense regime, \(\mathcal{R}=(0.1,0.1)\)--panel(a), the ASP grows approximately logarithmically with network size, \(\mathrm{ASP}\simeq \eta\ln N\), with \(\eta\simeq0.06\) for both Manna and BTW model. Increasing \(r_1\) while keeping \(r_2\) fixed preserves this approximate logarithmic behavior, although the fitted coefficient increases to \(\eta\simeq0.10\) for Manna and \(\eta\simeq0.08\) for BTW at \(r_1=0.9\). Such logarithmic growth is characteristic of small-world-like path-length scaling and is substantially slower than the power-law growth expected for regular finite-dimensional lattices, for which \(\mathrm{ASP}\propto N^{1/d}\) in dimension \(d\). By contrast, when both parameters are increased to \(\mathcal{R}=(0.7,0.7)\)--panel(b), sparse regime, the ASP is better described over the investigated range by an effective power law, \(\mathrm{ASP}\propto N^\eta\), with \(\eta\simeq0.30\) for Manna and \(\eta\simeq0.29\) for BTW and growth to $\eta\simeq0.5$ in \(\mathcal{R}=(0.9,0.9)\), see inset of Fig.~\ref{fig:ASP_N}b. These exponents indicate a stronger dependence of path length on network size than in the logarithmic regimes. Note that for large enough $r_2$ it reaches the exponent \(1/2\) for a two-dimensional regular lattice. For comparison, random networks with a fixed mean degree typically exhibit logarithmic path-length growth, \(\mathrm{ASP}\sim\ln N\)~\cite{Fronczak2004}, whereas scale-free networks can exhibit even slower growth, such as \(\mathrm{ASP}\sim\ln N/\ln\ln N\) for degree exponent \(\gamma=3\)~\cite{BollobasRiordan2004} and \(\mathrm{ASP}\sim\ln\ln N\) for \(2<\gamma<3\) under the appropriate network-model assumptions~\cite{CohenHavlin2003}. Self-similar fractal networks, in contrast, can display power-law scaling, \(\mathrm{ASP}\propto N^{1/d_B}\), where \(d_B\) is the box-covering dimension~\cite{SongHavlinMakse2005}. The observed change from approximately logarithmic to power-law growth therefore suggests that the path-length behavior is sensitive to the network construction parameters, particularly when both \(r_1\) and \(r_2\) are large. As we will see in the next section (\ref{sec:degree_distribution}), this is consistent with the fast growth of the mean degree in dense regime (\(\zeta\simeq0.9\)), which drives the network toward the fully connected limit, whereas the weak growth of \(\langle k\rangle\) in the sparse regime (\(\zeta\simeq0.1\)) leaves ASP free to increase. The community results provide a complementary view. In the dense regime, \(N_{\mathrm C}\propto N^{\delta}\) with \(\delta\simeq0.96\)--\(0.99\) implies that the typical module size (\(\langle s\rangle\simeq N/N_{\mathrm C}\propto N^{1-\delta}\)) stays roughly constant as the network grows. In an idealized caveman graph with modules linked only in a ring, ASP would grow almost linearly with \(N_{\mathrm C}\). The nearly flat ASP observed here therefore indicates abundant inter-community links acting as shortcuts, as in the Watts--Strogatz picture~\cite{WattsStrogatz1998}. In the sparse regime, \(\delta\simeq1.12\)--\(1.15\) indicates progressively smaller and more numerous modules with few links between them, a more fragmented, quasi-lattice-like organization consistent with the larger \(\eta\). Overall, the avalanche-induced networks interpolate between the regular and small-world limits~\cite{Fronczak2004,bullmore2011brain,ZamoraLopez2019}, moving from a finite-dimensional power-law regime when sparse to an almost size-independent regime when dense. This picture is supported by the clustering coefficient (Sec.~\ref{sec:clustering}): in the dense regime the high clustering (peak near \(C\simeq0.6\)) coexists with short, nearly size-independent paths, the small-world signature~\cite{WattsStrogatz1998}, while in the sparse regime the clustering decreases (peak near \(C\simeq0.5\)) and the paths lengthen. The modularity points the same way: \(Q\sim10^{-2}\) in the dense regime versus \(Q\simeq0.4\)--\(0.6\) in the sparse regime (Table~\ref{tab:modularity}), i.e., abundant inter-community shortcuts in the former and weakly connected modules in the latter. Overall, the Manna and BTW networks exhibit closely similar path-length scaling in each parameter regime, suggesting that the observed structural response is robust to the differences between their underlying stochastic and deterministic avalanche dynamics.

\section{Degree Distribution}\label{sec:degree_distribution}
The degree distribution provides a fundamental characterization of the connectivity structure of a network. For a network with $N$ nodes, the degree $k_i$ of node $i$ is defined as the number of edges incident to that node. The degree distribution $p(k)$ is the probability that a randomly selected node has degree $k$~\cite{newman2003structure, newman2010networks}, and satisfies the normalization condition
\begin{equation}
\sum_k p(k)=1.
\end{equation}
Its first moment defines the average degree,
\begin{equation}
\langle k\rangle = \sum_k k\,p(k)=\frac{2E}{N},
\label{eq:average_degree}
\end{equation}
where $E$ is the total number of edges. The network density is correspondingly given by
\begin{equation}
\rho=\frac{2E}{N(N-1)}
=\frac{\langle k\rangle}{N-1}.
\label{eq:network_density}
\end{equation}
These quantities provide complementary measures of network connectivity: $\langle k\rangle$ characterizes the typical number of connections per node, whereas $\rho$ measures the fraction of all possible node pairs that are connected.\\
In this section, we analyze the degree distributions $p(k)$ of the avalanche-induced networks generated by the Manna and BTW models for different system sizes and control parameters $r_1$ and $r_2$. There are strong numerical evidences that the degree distribution is given by the following superposition of Gamma distribution functions (GGD):
\begin{equation}
p_k(k) = A_k \left(1+B_k k^{\alpha_k}\right)
\exp\left[-\frac{1}{T}
\left(\frac{k}{\bar{k}}\right)^{\gamma_k}\right],
\label{Eq:pk}
\end{equation}
where \(A_k\) is a normalization factor, while \(B_k\), \(\alpha_k\), \(T\), and \(\gamma_k\) control the low-degree scaling and the high-degree cutoff of the distribution. Here, \(\bar{k}\) sets the characteristic degree scale of the distribution. The parameters were estimated by an unweighted nonlinear least-squares fit using \texttt{scipy.optimize.curve\_fit} (Levenberg--Marquardt algorithm). The quality of the fits is quantified by the coefficient of determination \(R^2\). The location of the maximum, \(k_{\mathrm{peak}}\), is determined by the corresponding derivative of Eq.~(\ref{Eq:pk}) and therefore depends on the fitting parameters. Approximating the normalization sum by an integral, $\sum_k\rightarrow\int dk$, gives
\begin{equation}
A_k\approx
\frac{\gamma_k}
{\bar{k}T^{1/\gamma_k}
\left[
\Gamma\left(\frac{1}{\gamma_k}\right)
+
B_k\bar{k}^{\alpha_k}
T^{\alpha_k/\gamma_k}
\Gamma\left(\frac{1+\alpha_k}{\gamma_k}\right)
\right]}.
\label{Eq:normalization}
\end{equation} 
The fitting parameters obtained for the Manna and BTW networks at different control parameters and network sizes are summarized in Table~\ref{tab:degree_fit_parameters}.\\

The connectivity regime of the avalanche-induced networks can be characterized in terms of the scaling of the number of edges with the network size. For an undirected network, Eq.~(\ref{eq:average_degree}) implies that if
\begin{equation}
E\sim N^2,
\end{equation}
then
\begin{equation}
\langle k\rangle\sim N,
\end{equation}
and the network remains densely connected as its size increases. In this case, the density $\rho$ remains finite in the large-$N$ limit. Conversely, for a sparse network,
\begin{equation}
E\sim N,\ \langle k\rangle\sim \mathrm{const.},\ \rho\sim N^{-1}\rightarrow0.
\end{equation}
Thus, the distinction between dense and sparse networks is determined by how the number of retained edges grows relative to the number of possible edges, rather than by the absolute value of $\langle k\rangle$ alone.\\
In the present networks, the parameters $r_1$ and $r_2$ are expected to control the density of the network: the regime $(r_1,r_2)=(\text{low},\text{low})$ therefore is expected to correspond to the dense regime, while $(r_1,r_2)=(\text{high},\text{high})$ produces a substantially more sparse network, which we refer to as the sparse regime. The latter exhibits fewer retained links and consequently larger effective distances between connected nodes as we have seen in the previous sections. Intermediate values of $r_1$ and $r_2$ continuously interpolate between these two connectivity regimes.

\begin{figure}[!ht]
    \centering
    \includegraphics[width=\columnwidth]{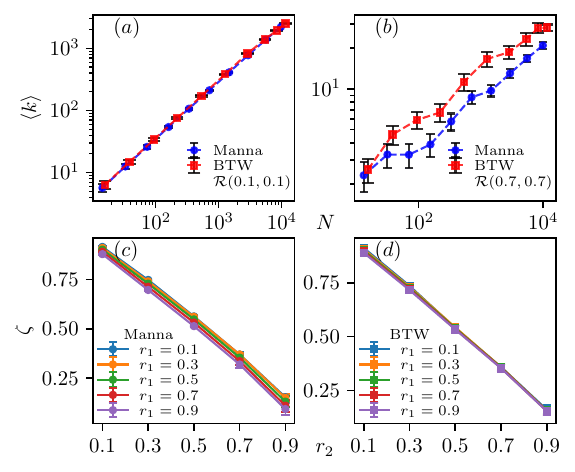}
    \caption{\justifying
    Scaling behavior of the average degree $\langle k \rangle$ as a function of network size $N$ for Manna and BTW models at two different regime: (a) Dense regime, $r_1 = 0.1, r_2 = 0.1$ and (b) sparse regime, $r_1 = 0.7, r_2 = 0.7$.  The error bars represent the standard error of the mean (SEM) calculated from the degree distributions. Panels (c) and (d) display the corresponding power-law exponents $\zeta$ (slopes) extracted from $\langle k \rangle \sim N^{\zeta}$ as a function of $r_2$ for various $r_1$ values, with error bars representing the fitting uncertainty.}
    \label{fig:avrage_degree_N}
\end{figure}

Figure~\ref{fig:avrage_degree_N} shows the scaling of the average degree \(\langle k\rangle\) with network size \(N\) for the Manna and BTW models in the dense and sparse regimes. The scaling of the average degree provides the most direct measure of the connectivity difference between the two regimes. For both models, the mean degree follows 
\begin{equation}
\langle k\rangle\propto N^\zeta  
\end{equation}
with \(\zeta\) increasing from approximately \(0.1\) in the sparse regime to \(0.9\) in the dense regime. Using the identity \(\langle k\rangle=2E/N\), these exponents imply 
\begin{equation}
E\propto N^{1+\zeta}   
\end{equation}
corresponding to effective edge-count exponents. Thus, the dense networks approach the quadratic edge scaling characteristic of dense graphs, whereas the sparse networks exhibit a much slower increase in connectivity. In the dense regime, the rapid growth of \(\langle k\rangle\) accounts for the nearly size-independent ASP and for the formation of compact modules whose number grows almost linearly with \(N\). In the sparse regime, the weak growth of \(\langle k\rangle\) (\(\zeta\simeq0.1\)) limits the availability of alternative routes, which explains the stronger size dependence of the path length and the more fragmented community structure. The same connectivity difference is reflected in the clustering coefficient and modularity: the denser networks have higher clustering and very low modularity, while the sparser ones have lower clustering and high modularity (Sec.~\ref{sec:clustering} and Table~\ref{tab:modularity}).

\begin{figure*}[!ht]
\centering
    \includegraphics[width=1\linewidth]{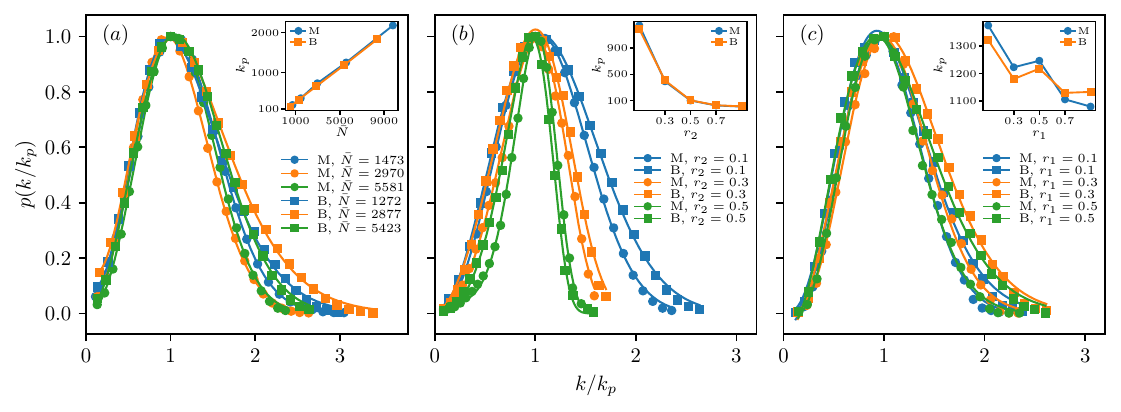}
    \caption{\justifying
    Degree distributions for the Manna ($M$) and BTW ($B$) models.
    (a) Degree distributions for a fixed control parameter
    $\mathcal{R}=(0.1,\,0.1)$ and different average network sizes
    $\bar{N}$. The inset shows the peak degree $k_p$ as a function
    of $\bar{N}$ for both models.
    (b) Degree distributions for fixed average network sizes,
    $\bar{N}=5581$ (Manna) and $\bar{N}=5423$ (BTW), with
    $r_1=0.1$ and varying $r_2$. The inset shows $k_p$ as a
    function of $r_2$ for five values:
    $r_2=0.1,\,0.3,\,0.5,\,0.7,\,0.9$.
    (c) Degree distributions for the same fixed average network
    sizes, $\bar{N}=5581$ (Manna) and $\bar{N}=5423$ (BTW),
    with $r_2=0.1$ and varying $r_1$. The inset shows $k_p$ as a
    function of $r_1$ for five values:
    $r_1=0.1,\,0.3,\,0.5,\,0.7,\,0.9$.
    In all main panels, symbols denote simulation data, while
    solid curves represent the best nonlinear fits. Lines in the
    insets connect the corresponding $k_p$ values. The fitting
    parameters are reported in Table~\ref{tab:degree_fit_parameters}.
    }
\label{fig:degree_N_R}
\end{figure*}

Figure~\ref{fig:degree_N_R} presents the fitted degree distributions for different network sizes and values of $r_1$ and $r_2$. In all cases, the proposed functional form provides an excellent description of the numerical data, with $R^2>0.995$ for all distributions considered. The systematic variation of the distributions with the control parameters demonstrates that network filtration does not alter the functional form of the GGD, but rather modifies its effective (fitting) parameters. This indicates that the local connectivity organization of the networks is affected by changes in $(r_1,r_2)$, while the underlying rules governing pattern formation remain unchanged.

The insets of Figure~\ref{fig:degree_N_R} further illustrate the dependence of the peak degree $k_p$ on the network size and filtration parameters. As expected, similar to the behavior of the average degree, $k_p$ increases linearly with the average network size $\bar{N}$ in both the BTW and Manna models, indicating that larger networks exhibit higher peak degrees. Furthermore, increasing either $r_1$ or $r_2$ leads to a systematic decrease in $k_p$. This behavior is consistent with the progressive sparsification of the networks induced by increasing the filtration parameters, which removes weaker links and reduces the characteristic degree around which the distribution is peaked. Thus, the observed decrease in $k_p$ provides further evidence of the reduction in network connectivity as the filtration becomes more restrictive. Despite these common trends, the detailed form of $p(k)$ differs between the Manna and BTW networks, reflecting the distinct stochastic and deterministic rules governing the underlying avalanche dynamics.

\begin{figure}[t]
    \centering
    \includegraphics[width=\columnwidth]{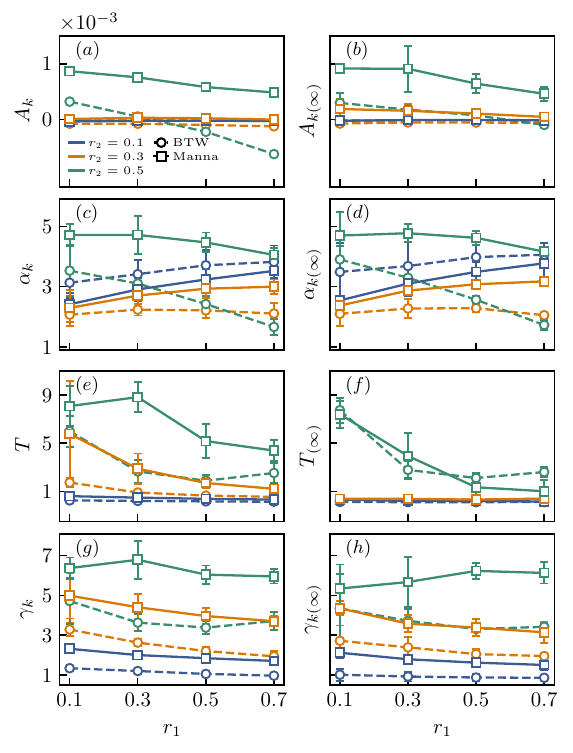}
    \caption{\justifying Behavior of the fitting parameters of the degree distribution as a function of the external control parameters $r_1$ and $r_2$ for the Manna and BTW models. The degree distributions are fitted with the function given in Eq.~\eqref{Eq:pk} (see Fig.~\ref{fig:degree_N_R} for the fits). Left column (a, c, e, g): fitting parameters $A_k$, $\alpha_k$, $T$, and $\gamma_k$ for the mean lattice size $\langle N \rangle \approx 5500$. Right column (b, d, f, h): the corresponding values in the limit $N \to \infty$, obtained by a linear extrapolation in $1/N$. The values and errors of these parameters are listed in Table~\ref{tab:degree_fit_parameters}.}
    \label{fig:fitparams}
\end{figure}

The dependence of the fitting parameters on the control parameters is summarized in Fig.~\ref{fig:fitparams} and Table~\ref{tab:degree_fit_parameters}. The left column of Fig.~\ref{fig:fitparams} shows the parameters $A_k$, $\alpha_k$, $T$, and $\gamma_k$ at the mean lattice size $\langle N\rangle\approx 5500$. Our numerical results support the hypothesis that the parameters run linearly with $1/N$ as follows:
\begin{equation}
x(N)=x_\infty+\frac{c}{N},
\end{equation}
where $x\equiv A_k,\alpha_k,T$ and $\gamma_k$, and $x_\infty$ is an extrapolated estimation of the exponent in the thermodynamic limit $N\to\infty$, and $c$ is a non-universal unimportant fitting parameter. The right column of Fig.~\ref{fig:fitparams} shows these extrapolated in terms of $(r_1,r_2)$.

The ``effective temperature'' $T$ quantifies the variance of the distribution, for which a clear trend is observed as well as $\gamma_k$: both increase with $r_2$ for the two models and for all values of $r_1$ considered (Table~\ref{tab:degree_fit_parameters}). For example, at $r_1=0.1$, $T$ increases from about $0.5$--$0.6$ at $r_2=0.1$ to about $8$--$9$ at $r_2=0.5$, and $\gamma_k$ increases from about $1.8$--$2.3$ to about $5.8$--$6.1$. The exponent $\alpha_k$ varies more weakly and remains of order $1.5$--$3.5$ over the whole range, with somewhat larger values for the Manna model than for the BTW model at most parameter values. The amplitude $A_k$ is compatible with zero within the fitting errors, and the coefficient $B_k$ is poorly constrained, with errors that in many cases are high, Table~\ref{tab:degree_fit_parameters} for more information.

Comparing the two models in Fig.~\ref{fig:fitparams}, the parameters of the Manna and BTW networks follow qualitatively the same dependence on $r_1$ and $r_2$, but differ quantitatively, most clearly in $\alpha_k$ and in the growth of $T$ with $r_2$.

\begin{table*}[t]
    \centering
    \caption{Fitting parameters of the degree distribution, Eq.~\eqref{Eq:pk}, for the BTW and Manna models at the mean Network size $\langle N \rangle \approx 5500$, for different values of the external control parameters $r_1$ and $r_2$. Errors are the standard errors of the fit; $A_k$ and $B_k$ are written as $(\text{value}\pm\text{error})\times10^{n}$. $R^2$ is the coefficient of determination.}
    \label{tab:degree_fit_parameters}
    \scriptsize
    \setlength{\tabcolsep}{4pt}
    \renewcommand{\arraystretch}{1.1}
    \begin{tabular}{@{}cc l
        @{\hspace{2em}(}S[table-format=-1.3] @{\,$\pm$\,} S[table-format=1.3] @{)\,} c
        @{\hspace{2em}(}S[table-format=-1.3] @{\,$\pm$\,} S[table-format=1.3] @{)\,} c @{\hspace{2em}}
        S[table-format=1.3] @{\,$\pm$\,} S[table-format=1.3]
        S[table-format=1.3] @{\,$\pm$\,} S[table-format=1.3]
        S[table-format=1.3] @{\,$\pm$\,} S[table-format=1.3]
        S[table-format=1.3]@{}}
        \toprule
        $r_1$ & $r_2$ &
        \multicolumn{1}{l@{\hspace{2em}}}{Model}
        & \multicolumn{3}{c}{$A_k$}
        & \multicolumn{3}{c}{$B_k$}
        & \multicolumn{2}{c}{$\alpha_k$}
        & \multicolumn{2}{c}{$T$}
        & \multicolumn{2}{c}{$\gamma_k$}
        & {$R^2$} \\
        \midrule
        \cellcolor{r1a} & \multirow{2}{*}{0.1} & BTW   & -1.75 & 0.04 & $\times10^{-5}$ & -1.35 & 0.12 & $\times10^{-7}$ & 3.131 & 0.335 & 0.258 & 0.041 & 1.335 & 0.125 & 0.997 \\
        \cellcolor{r1a} &  & Manna & -3.24 & 0.05 & $\times10^{-5}$ & -2.12 & 0.22 & $\times10^{-6}$ & 2.417 & 0.207 & 0.610 & 0.076 & 2.311 & 0.155 & 0.997 \\
        \cmidrule{2-16}
        \cellcolor{r1a} & \multirow{2}{*}{0.3} & BTW   & -7.32 & 0.25 & $\times10^{-5}$ & -3.92 & 0.17 & $\times10^{-4}$ & 2.071 & 0.238 & 1.737 & 0.404 & 3.282 & 0.318 & 0.994 \\
        \cellcolor{r1a} &  & Manna & 1.14 & 0.66 & $\times10^{-5}$ & 5.080 & 0.032 & $\times10^{-4}$ & 2.296 & 0.591 & 5.773 & 4.359 & 4.984 & 1.148 & 0.961 \\
        \cmidrule{2-16}
        \cellcolor{r1a} & \multirow{2}{*}{0.5} & BTW   & 3.22 & 0.15 & $\times10^{-4}$ & 8.63 & 0.70 & $\times10^{-6}$ & 3.531 & 0.846 & 5.996 & 1.285 & 4.713 & 1.136 & 0.970 \\
        \cellcolor{r1a}\multirow{-6}{*}{0.1} &  & Manna & 8.680 & 0.086 & $\times10^{-4}$ & 2.08 & 0.38 & $\times10^{-8}$ & 4.711 & 0.376 & 8.073 & 1.649 & 6.369 & 0.533 & 0.996 \\
        \midrule
        \cellcolor{r1b} & \multirow{2}{*}{0.1} & BTW   & -1.56 & 0.05 & $\times10^{-5}$ & -4.08 & 0.34 & $\times10^{-8}$ & 3.415 & 0.462 & 0.218 & 0.045 & 1.193 & 0.143 & 0.997 \\
        \cellcolor{r1b} &  & Manna & -2.05 & 0.07 & $\times10^{-5}$ & -1.89 & 0.15 & $\times10^{-7}$ & 2.909 & 0.390 & 0.488 & 0.103 & 1.996 & 0.220 & 0.997 \\
        \cmidrule{2-16}
        \cellcolor{r1b} & \multirow{2}{*}{0.3} & BTW   & -7.36 & 0.17 & $\times10^{-5}$ & -2.09 & 0.10 & $\times10^{-4}$ & 2.239 & 0.193 & 0.913 & 0.134 & 2.623 & 0.189 & 0.997 \\
        \cellcolor{r1b} &  & Manna & 3.37 & 0.42 & $\times10^{-5}$ & 2.400 & 0.054 & $\times10^{-5}$ & 2.705 & 0.461 & 2.889 & 1.260 & 4.399 & 0.676 & 0.986 \\
        \cmidrule{2-16}
        \cellcolor{r1b} & \multirow{2}{*}{0.5} & BTW   & 5.55 & 0.78 & $\times10^{-5}$ & 4.520 & 0.054 & $\times10^{-4}$ & 3.104 & 0.379 & 2.658 & 0.927 & 3.629 & 0.422 & 0.992 \\
        \cellcolor{r1b}\multirow{-6}{*}{0.3} &  & Manna & 7.57 & 0.13 & $\times10^{-4}$ & 2.90 & 0.50 & $\times10^{-8}$ & 4.717 & 0.624 & 8.818 & 4.863 & 6.786 & 0.945 & 0.989 \\
        \midrule
        \cellcolor{r1c} & \multirow{2}{*}{0.1} & BTW   & -1.56 & 0.06 & $\times10^{-5}$ & -1.200 & 0.097 & $\times10^{-8}$ & 3.710 & 0.514 & 0.174 & 0.036 & 1.048 & 0.131 & 0.998 \\
        \cellcolor{r1c} &  & Manna & -2.02 & 0.06 & $\times10^{-5}$ & -2.94 & 0.26 & $\times10^{-8}$ & 3.239 & 0.357 & 0.389 & 0.067 & 1.839 & 0.170 & 0.998 \\
        \cmidrule{2-16}
        \cellcolor{r1c} & \multirow{2}{*}{0.3} & BTW   & -9.55 & 0.22 & $\times10^{-5}$ & -2.35 & 0.15 & $\times10^{-4}$ & 2.215 & 0.263 & 0.656 & 0.120 & 2.197 & 0.213 & 0.996 \\
        \cellcolor{r1c} &  & Manna & 2.47 & 0.27 & $\times10^{-5}$ & 1.280 & 0.022 & $\times10^{-5}$ & 2.933 & 0.317 & 1.700 & 0.409 & 3.958 & 0.384 & 0.995 \\
        \cmidrule{2-16}
        \cellcolor{r1c} & \multirow{2}{*}{0.5} & BTW   & -2.200 & 0.082 & $\times10^{-4}$ & -2.180 & 0.069 & $\times10^{-3}$ & 2.425 & 0.274 & 1.892 & 0.482 & 3.376 & 0.335 & 0.993 \\
        \cellcolor{r1c}\multirow{-6}{*}{0.5} &  & Manna & 5.830 & 0.075 & $\times10^{-4}$ & 1.78 & 0.21 & $\times10^{-7}$ & 4.467 & 0.330 & 5.174 & 1.380 & 6.039 & 0.462 & 0.997 \\
        \midrule
        \cellcolor{r1d} & \multirow{2}{*}{0.1} & BTW   & -1.69 & 0.06 & $\times10^{-5}$ & -8.97 & 0.72 & $\times10^{-9}$ & 3.822 & 0.544 & 0.150 & 0.031 & 0.961 & 0.124 & 0.998 \\
        \cellcolor{r1d} &  & Manna & -2.36 & 0.05 & $\times10^{-5}$ & -5.49 & 0.60 & $\times10^{-9}$ & 3.522 & 0.355 & 0.326 & 0.051 & 1.701 & 0.146 & 0.999 \\
        \cmidrule{2-16}
        \cellcolor{r1d} & \multirow{2}{*}{0.3} & BTW   & -1.20 & 0.03 & $\times10^{-4}$ & -3.94 & 0.29 & $\times10^{-4}$ & 2.109 & 0.353 & 0.549 & 0.131 & 1.935 & 0.258 & 0.993 \\
        \cellcolor{r1d} &  & Manna & 1.40 & 0.20 & $\times10^{-6}$ & 2.04 & 0.002 & $\times10^{-4}$ & 3.001 & 0.238 & 1.218 & 0.191 & 3.699 & 0.260 & 0.998 \\
        \cmidrule{2-16}
        \cellcolor{r1d} & \multirow{2}{*}{0.5} & BTW   & -6.20 & 0.15 & $\times10^{-4}$ & -1.630 & 0.080 & $\times10^{-2}$ & 1.665 & 0.261 & 2.530 & 0.799 & 3.705 & 0.466 & 0.985 \\
        \cellcolor{r1d}\multirow{-6}{*}{0.7} &  & Manna & 4.860 & 0.068 & $\times10^{-4}$ & 1.79 & 0.14 & $\times10^{-6}$ & 4.053 & 0.241 & 4.385 & 0.860 & 5.950 & 0.357 & 0.998 \\
        \bottomrule
    \end{tabular}
\end{table*}

\section{Betweenness Centrality}\label{sec:betweenness}
Betweenness centrality quantifies the importance of a node in facilitating communication across a network by measuring the fraction of shortest paths that pass through it. Nodes with high betweenness centrality act as bridges connecting different regions of the network and therefore play a crucial role in maintaining global connectivity~\cite{newman2010networks}. For a node $v$, the betweenness centrality is defined as
\begin{equation}
b(v)=\sum_{s\neq v\neq t}
\frac{\sigma_{st}(v)}
{\sigma_{st}},
\label{eq:BC}
\end{equation}
where $\sigma_{st}$ is the total number of shortest paths between nodes $s$ and $t$, and $\sigma_{st}(v)$ denotes the number of those paths that pass through node $v$. In the context of avalanche-induced networks, nodes with large betweenness centrality correspond to lattice sites that mediate communication between different active regions of an avalanche and therefore represent structurally important locations within the network. 

\begin{figure*}[!ht]
    \centering
        \includegraphics[width=\textwidth]{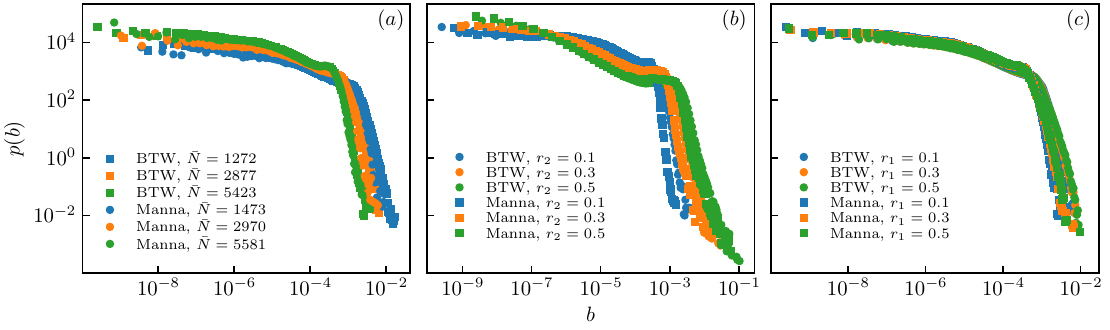}
    \caption{\justifying
    Normalized betweenness-centrality distributions for the Manna and BTW models. (a) Distributions for a fixed control parameter, $\mathcal{R}=(0.1,0.1)$, and different average network sizes, $\bar{N}$. (b) Distributions for fixed average network sizes, $\bar{N}=5581$ (Manna) and $\bar{N}=5423$ (BTW), with $r_1=0.1$ and varying $r_2$. (c) Distributions for fixed average network sizes, $\bar{N}=2970$ (Manna) and $\bar{N}=2877$ (BTW), with $r_2=0.1$ and varying $r_1$. Symbols represent simulation data.
    }
    \label{fig:betweenness}
\end{figure*}

\begin{figure}[!ht]
    \centering
        \includegraphics[width=\columnwidth]{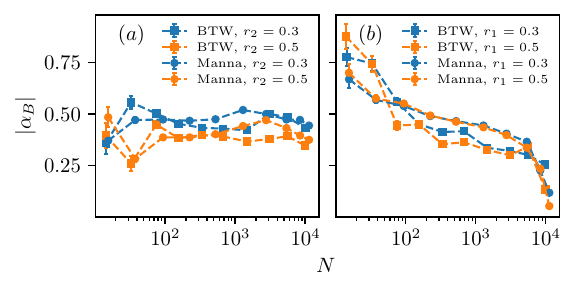}
    \caption{\justifying
Betweenness-centrality scaling exponent $|\alpha_B|$ vs. network size $N$ for Manna and BTW models. 
(a) Fixed $r_1=0.1$ with $r_2 = 0.3, 0.5$. 
(b) Fixed $r_2=0.1$ with $r_1 = 0.3, 0.5$. 
Symbols indicate models; colors denote parameter values. Exponents are extracted from power-law fits over the 10\%--60\% data range, with error bars showing fit uncertainties.}
    \label{fig:Exponent_B_N}
\end{figure}

The betweenness-centrality distributions of networks derived from both the Manna and BTW sandpile models exhibit scale-free behavior and are described by a power-law distribution. Figure~\ref{fig:betweenness} presents the betweenness-centrality distributions for different avalanche bins and network regimes. Two slopes are distinguishable in this figure for all $\bar{N}$ and $(r_1,r_2)$ values. As an instance, for BTW$_{\bar{N}=272}(\mathcal{R}=(0.1,0.1))$ after a transient behavior, the first power-law decay is in $I_1\sim[10^{-6}-10^{-3}]$, which is almost three decades, and the second (highly decaying) interval $I_2$ starting from $\sim 10^{-3}$ and ending up to $\sim 10^{-2}$. We concentrate on the larger interval, the exponents of which are reported in Fig.~\ref{fig:Exponent_B_N}, where we see that the exponent are close for the fractional number $\frac{1}{2}$ in the sparse regime, while in dense networks the decay is faster for smaller networks and the decay rate decreases as the network size increases. 
This behavior indicates that in small, dense networks, shortest-path traffic is highly concentrated on a few central nodes, 
while larger networks allow for a more balanced distribution of paths, reducing extreme centralization. 
The trend is similar in both the Manna and BTW models, suggesting that finite-size effects dominate the small-network behavior.

\begin{figure*}[!ht]
    \centering
        \includegraphics[width=\textwidth]{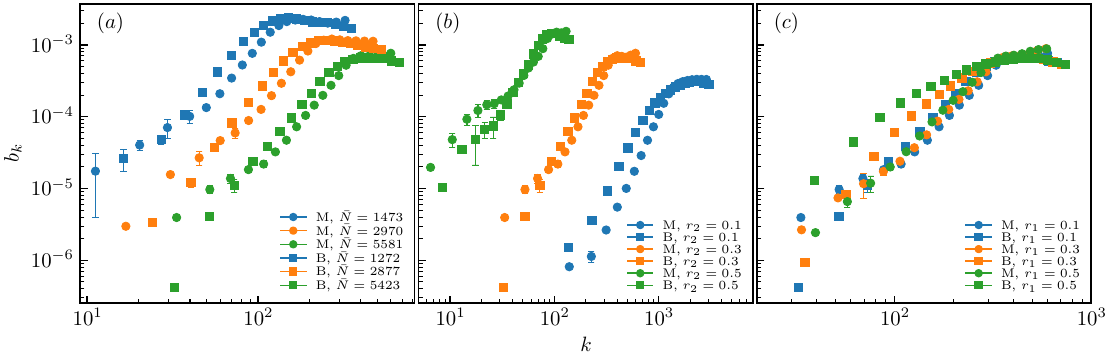}
    \caption{\justifying
    Correlation between betweenness and degree for the Manna and BTW models. (a) Distributions for a fixed control parameter, $\mathcal{R}=(0.1,0.3)$, and different average network sizes, $\bar{N}$. (b) Distributions for fixed average network sizes, $\bar{N}=5581$ (Manna) and $\bar{N}=5423$ (BTW), with $r_1=0.1$ and varying $r_2$. (c) Distributions for fixed average network sizes, $\bar{N}=2970$ (Manna) and $\bar{N}=2877$ (BTW), with $r_2=0.3$ and varying $r_1$. Symbols represent simulation data.
    }
    \label{fig:b_k}
\end{figure*}

To examine the source of this multi-scaling behavior, we consider the betweenness-degree scaling behavior. Numerical results in Fig.~\ref{fig:b_k} presents this function, where two distinct behaviors are distinguishable. As can be seen, the behavior of betweenness with respect to degree follows an approximately power-law form over a well-defined intermediate range of $k$, before deviating from it at large $k$. More precisely, in the small scales were $b\in I_1$, we see a power-law growth as follows:
\begin{equation}
b = C\, k^{\eta},
\label{eq:b_k_relation}
\end{equation}
where $\eta$ is a positive scaling exponent and $C$ is a proportionality constant. In the other hand, for $b\in I_2$, $b$ saturates to a more or less constant value, resulting to a fast decay as we observed in Fig.~\ref{fig:betweenness}. The regime $I_2$ corresponds to fast decay regime (the tail) of $p(k)$. Such saturation of betweenness centrality at high degrees has also been discussed in studies of complex networks, where the degree--betweenness relationship is shown to depend on the underlying network topology and loop structure ~\cite{barthelemy2004betweenness}. In particular, the presence of alternative shortest paths can limit the increase of betweenness centrality even for highly connected nodes.

Using the fact that $\frac{dk}{db}
=
\frac{1}{\eta}
C^{-1/\eta}
b^{\frac{1}{\eta}-1}$ in $I_1$, the equality of probabilities give us: 
\begin{equation}
\begin{split}
P_b(b) &= p_k(k(b)) 
\left| \frac{dk}{db} \right|,\\
&=A_b b^{-\delta} \left[ 1+ B_b b^{\alpha_b} \right] \exp\left[ -\frac{1}{T} \left( \frac{b}{\bar{b}} \right)^{\gamma_b}\right].
\end{split}
\label{eq:Pb_full}
\end{equation}
where $A_b\equiv A_k\frac{C^{-1/\eta}}{\eta}$, $B_b\equiv B_k/\eta C^{(\alpha_k+1)/\eta}$, and $\bar{b}\equiv C\bar{k}^\eta$. We have also defined new exponents
\begin{equation}
\delta\equiv 1-\frac{1}{\eta},\ \alpha_b\equiv \alpha_k/\eta,\ \gamma_b\equiv \gamma_k/\eta,
\end{equation}
that describe the scaling properties of $P_b$. For example, for small $b$ values, one may omit the exponential term, giving rise in the leading term to
\begin{equation}
P_b(b) \sim 
b^{-\delta}.
\end{equation} 
Note that, the exponent $\delta$ is considered as a measure which describes scale-free networks~\cite{PhysRevLett.87.278701, barthelemy2004betweenness, GOH200372}, but here we do know that the network is not scale-free, and the source of this power-law relation is the scaling relation between $k$ and $b$ Eq.~\ref{eq:b_k_relation}. For large $b$ however, the cutoff comes to game, and $P_b$ transforms into
\begin{equation}
P_b(b) \sim 
b^{\alpha'_b}
\exp\!\left[
-\frac{1}{T} \left( \frac{b}{\bar{b}} \right)^{\gamma_b}
\right],
\end{equation}
where
\begin{equation}
\alpha'_b
=\alpha_b-\delta.
\end{equation}
This result explains the fact that the tail exponent of the betweenness distribution is re-normalized by the degree--betweenness scaling exponent $\eta$. 

\section{Clustering Coefficient}\label{sec:clustering}
\begin{figure*}[t]
\centering
\includegraphics[width=\linewidth]{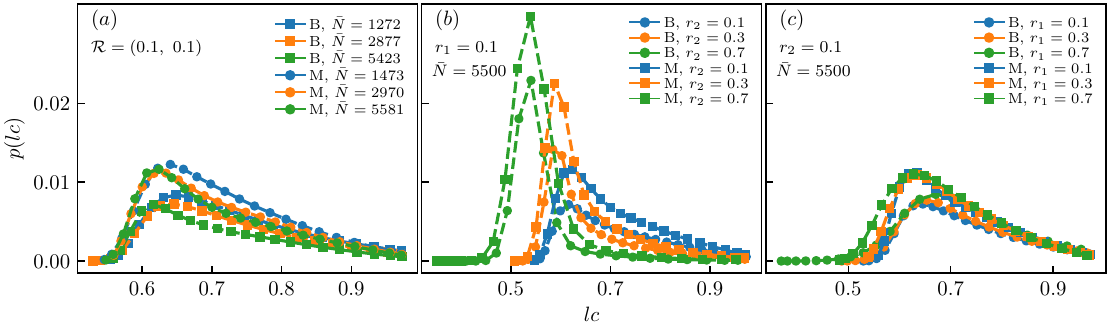}
\caption{Distribution of the local clustering coefficient for the Manna and BTW models. Panels (a): dependence on $N$ in the dense regimes. Panels (b): dependence on $r_2$ in fixed $\bar{N}$ and $r_1$. and Panels (c): dependence on $r_1$ in fixed $\bar{N}$ and $r_2$.}
\label{fig:clustering}
\end{figure*}

The local clustering coefficient ($lc$) quantifies the extent to which the neighbors of a given node are interconnected, reflecting the tendency to form densely connected local groups and triangular structures. High clustering, together with short average path lengths, is a characteristic feature of small-world networks~\cite{WattsStrogatz1998,newman2003structure}. Fig.~\ref{fig:clustering} shows the distribution of the local clustering coefficient of the Manna and BTW networks. In all cases the distribution is peaked and is concentrated at high values: most of the nodes have \(lc\gtrsim0.4\), the distribution extends up to \(lc=1\), and the maximum lies in the range \(0.5\lesssim lc\lesssim0.7\). The shape of the distribution is insensitive to the network size, as seen in panel~(a), and, as shown in panel~(c), it is also almost insensitive to \(r_1\).
In contrast, it responds clearly to \(r_2\). In the dense regime, \(\mathcal{R}=(0.1,0.1)\), the distribution shifts toward larger clustering and its peak lies near \(lc\simeq0.6\), whereas in the sparse regime, \(\mathcal{R}=(0.7,0.7)\), it shifts toward smaller values and the peak moves to \(lc\simeq0.5\). Both models show the similar behavior.

The high clustering is expected from the construction of the networks: nodes that take part in the same avalanches are connected to each other, so triangles form naturally. The shift with \(r_2\) is consistent with the other structural measures. In the dense regime, the large mean degree (\(\zeta\simeq0.9\)) increases the number of triangles and, together with the short, nearly size-independent path length (Sec.~\ref{sec:ASPL}), gives the combination of \textit{high clustering and short paths} that characterizes small-world networks~\cite{WattsStrogatz1998}. The weak modularity found there (\(Q\sim10^{-2}\), Table~\ref{tab:modularity}) means that the dense networks are locally clustered but do not split into well-separated modules. In the sparse regime, fewer links reduce the clustering slightly, while the modularity is large (\(Q\simeq0.4\)--\(0.6\)) and the path length grows as a power law. This points to a more fragmented, quasi-lattice-like organization, with clustered groups of nodes connected by few inter-community links.

\section{Assortativity as a Measure distinguishing BTW and Manna universality Classes}\label{sec:assortativity}
In the complex network representations of the Manna and BTW sandpile models, the assortativity coefficient exhibits distinct behaviors depending on network density and model dynamics. It is defined as 
\begin{equation}
r_{ij}=\frac{\langle k_ik_j\rangle-\langle k\rangle^2}{\langle k^2\rangle-\langle k\rangle^2}
\end{equation}
This coefficient quantifies the degree--degree correlations between vertices connected by an edge. Positive values indicate assortative mixing, meaning that vertices tend to connect to others with similar degrees, whereas negative values indicate disassortative mixing, in which vertices tend to connect to others with dissimilar degrees. Values close to zero suggest weak degree correlations~\cite{Newman2002Assortative,Newman2003Mixing}. The average assortativity is defined as $\bar{r}\equiv \frac{1}{\bar{N}(\bar{N}-1)}\sum_{i<j}r_{ij}$.

\begin{figure}[!ht]
    \centering
        \includegraphics[width=\columnwidth]{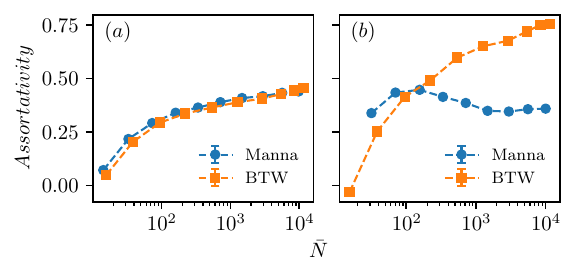}
    \caption{\justifying
    Assortativity of Manna and BTW models across network sizes ($N_1$--$N_{10}$) in (a) the dense regime $\mathcal{R}=(0.1,0.1)$ and (b) the sparse regime $\mathcal{R}=(0.7,0.7)$. Error bars represent SEM.}
    \label{fig:Assortativity_N}
\end{figure}

Figure~\ref{fig:Assortativity_N} shows Assortativity in terms of the network size for the BTW and Manna models and $\mathcal{R}=(0.1,0.1)$ (dense) and $\mathcal{R}=(0.7,0.7)$ (sparse) regimes. In dense networks, both models show a similar increasing trend of assortativity with system size, indicating that high connectivity suppresses microscopic dynamical differences and promotes comparable levels of degree–degree correlation. In contrast, in sparse networks, the Manna model maintains a positive but nearly constant assortativity, suggesting the emergence of a statistically stable and self-organized critical structure independent of system size. The BTW model, however, displays a positive and increasing assortativity as the network grows, reflecting the development of stronger correlations among nodes with similar degrees and a more hierarchical interaction structure. These observations highlight the stochastic nature of the Manna model, which leads to stable critical behavior, versus the deterministic dynamics of the BTW model, which generate progressively ordered and correlated topologies in larger systems.

We suggest that \textit{assortativity is the network metric that distinguishes between the Manna and BTW universality classes}. In Appendix~\ref{SEC:Measures} we discuss the other network measures we considered in this work. 

\section{Shannon Entropy Associated with Degree Centrality}
\label{sec:entropy}

To quantify the heterogeneity of the degree distribution, we consider the
Shannon entropy associated with the degree centrality. The Shannon entropy
provides a measure of the diversity or uncertainty of the distribution and
is defined as
\begin{equation}
\mathcal{S}_{\text{sh}}
=
-\sum_k p(k)\ln p(k),
\label{Eq:Shannon_entropy}
\end{equation}
where $p(k)$ is given in Eq.~\ref{Eq:pk}. For a sufficiently large network, the discrete sum can be
approximated by a continuum integral using the Euler-Maclaurin formula
\begin{equation}
\mathcal{S}_{\text{sh}}
\approx
-\int_1^\infty
p(k)\ln p(k)\,\mathrm{d}k.
\label{Eq:Shannon_entropy_continuous}
\end{equation}
A larger value of entropy ($\mathcal{S}$) indicates a broader and more heterogeneous degree distribution, whereas a smaller value corresponds to a more concentrated distribution and hence a more homogeneous degree structure. Thus, the entropy provides a compact measure of the diversity of connectivity  patterns in the avalanche-induced networks.\\
In the present analysis, the entropy is evaluated from the degree
distribution of each network and then averaged over the corresponding
ensemble of realizations. \\

The entropy in Eq.~\ref{Eq:Shannon_entropy} can be written as
\begin{equation}
\begin{split}
\mathcal{S}_{\mathrm{sh}} &= \ln N - D_{\mathrm{KL}}(p \,\|\, u), \\
D_{\mathrm{KL}}(p \,\|\, u) &= \sum_{k=1}^{N} p(k)\,\ln\frac{p(k)}{u(k)}, 
\end{split}
\label{Eq:entropy_KL}
\end{equation}
where $u(k)=1/N$ is the uniform distribution and $D_{\mathrm{KL}}(p\|u)\geq0$ is the Kullback--Leibler divergence from it~\cite{CoverThomas2006}. Hence, one ends up with a inequality relation 
\begin{equation}
\mathcal{S}_{\mathrm{sh}}\leq\mathcal{S}_{\mathrm{sh}}^{\text{max}}\equiv\ln N    
\end{equation}
with $\mathcal{S}_{\mathrm{sh}}^{\text{max}}$ being maximal entropy accessible for the case where if and only if all nodes have equal degree (in regular networks). The entropy deficit $\ln N-\mathcal{S}_{\mathrm{sh}}=D_{\mathrm{KL}}$ measures the heterogeneity of the normalized degree sequence.

\begin{figure}[!ht]
    \centering
    \includegraphics[width=\linewidth]{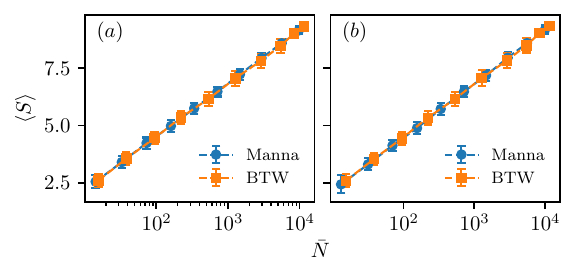}
    \caption{\justifying
    Average Shannon entropy $\mathcal{S}_{\mathrm{sh}}=-\sum_i p_i\ln p_i$ of the normalized degree sequence, $p_i=k_i/\sum_j k_j$, as a function of the average network size $\bar{N}$ for the Manna and BTW models in (a) the dense regime, $\mathcal{R}=(0.1,0.1)$, and (b) the sparse regime, $\mathcal{R}=(0.7,0.7)$. Isolated nodes are excluded, so $N$ is the number of nodes of each network. Symbols show the average over the network ensemble and error bars are the standard error of the mean (SEM). 
    The solid lines are fits of Eq.~(\ref{Eq:entropy_scaling}), $\mathcal{S}_{\mathrm{sh}}\simeq\sigma\ln\bar{N}+c$, with $\sigma\simeq1$ and $c\simeq-0.16$ for both models and both regimes, and the dashed line is the upper bound $\ln\bar{N}$. The constant gap between the data and the dashed line is the entropy deficit $D_{\mathrm{KL}}(p\|u)\simeq0.16$, Eq.~(\ref{Eq:entropy_KL}).
    }
    \label{fig:entropy}
\end{figure}

Figure~\ref{fig:entropy} shows the average Shannon entropy as a function of the average network size $\bar{N}$ for the Manna and BTW models in the dense regime, $\mathcal{R}=(0.1,0.1)$, panel (a), and in the sparse regime, $\mathcal{R}=(0.7,0.7)$, panel (b). In both regimes and for both models, the entropy grows logarithmically with network size,
\begin{equation}
\mathcal{S}_{\mathrm{sh}}\simeq\sigma\ln\bar{N}+c,
\label{Eq:entropy_scaling}
\end{equation}
with slope $\sigma\simeq1$ and intercept $c\simeq-0.16$. Over $\bar{N}\simeq10$--$10^{4}$, the entropy increases from about $2.5$ to $9$. A unit slope indicates that $\mathcal{S}_{\mathrm{sh}}$ grows at approximately the same rate as its upper bound $\ln\bar{N}$. Moreover, using Eq.~\ref{Eq:entropy_KL}, the intercept implies an approximately size-independent entropy deficit, $D_{\mathrm{KL}}(p\|u)\simeq0.16$.

To relate this entropy deficit to degree fluctuations, we introduce the coefficient of variation (CV) of the degree distribution,
\begin{equation}
\mathrm{CV}_k=\frac{\sigma_k}{\langle k\rangle},
\qquad
\sigma_k^2=\sum_k p(k)\bigl(k-\langle k\rangle\bigr)^2,
\label{Eq:degree_CV}
\end{equation}
where $\langle k\rangle=\sum_k k\,p(k)$ and $\sigma_k$ is the standard deviation of the degree. For small deviations from a reference distribution $u(k)$, the KL divergence admits a quadratic expansion. Writing $p(k)=u(k)[1+\epsilon_k]$, with $|\epsilon_k|\ll1$ and $\sum_k u(k)\epsilon_k=0$, gives
\begin{equation}
D_{\mathrm{KL}}(p\|u)
=\sum_k u(k)(1+\epsilon_k)\ln(1+\epsilon_k)
\simeq\frac{1}{2}\sum_k u(k)\epsilon_k^2.
\label{Eq:KL_quadratic}
\end{equation}
The often-used estimate
\begin{equation}
D_{\mathrm{KL}}\approx\frac{1}{2}\mathrm{CV}_k^2
=\frac{1}{2}\left(\frac{\sigma_k}{\langle k\rangle}\right)^2
\label{Eq:KL_CV_approx}
\end{equation}
If this approximation is applicable, the observed deficit $D_{\mathrm{KL}}\simeq0.16$ yields
\begin{equation}
\mathrm{CV}_k\approx\sqrt{2D_{\mathrm{KL}}}
\simeq\sqrt{0.32}\simeq0.57,
\label{Eq:CV_estimate}
\end{equation}
i.e., a coefficient of variation of approximately $0.6$ and does not depend on $\bar{N}$. This agrees with the peaked degree distributions found above and shows that the relative heterogeneity of the degrees stays the same as the networks grow. For comparison, in an Erd\H{o}s--R\'enyi graph with mean degree $\langle k\rangle$ the deficit is $D_{\mathrm{KL}}\approx1/(2\langle k\rangle)$~\cite{ErdosRenyi1959}, which vanishes as $\langle k\rangle$ grows. The finite constant deficit found here therefore shows that the avalanche-induced networks are more heterogeneous than random graphs of the same density, so logarithmic growth alone does not make them similar to random graphs.

The entropy scaling is almost the same in the dense and sparse regimes, whereas the average degree, the average shortest path, and the modularity differ strongly between them. The heterogeneity of the normalized degree sequence is therefore not what distinguishes the two regimes, and $\mathcal{S}_{\mathrm{sh}}$ complements the global topological measures.

\section{Mapping to a Dual Thermodynamic System}\label{sec:dul_system}
The generalized degree distribution obtained for avalanche-induced networks can be interpreted within the framework of an effective equilibrium statistical-mechanical system, even though the original system is out of equilibrium. This correspondence introduces a dual thermodynamic description, providing a statistical-mechanical interpretation of the observed network topology.\\
Let us consider an effective equilibrium system with total energy
\begin{equation}
E=\sum_q n_q \epsilon_q,
\end{equation}
where $q$ represents the microscopic state variable, $n_q$ denotes the occupation number of the single particle energy level $\epsilon_q$. Motivated by the functional form of the degree distribution, we assume an anomalous power-law dispersion relation,
\begin{equation}
\epsilon_q=\left(\frac{q}{\bar{q}}\right)^{\gamma},
\label{Eq:AnDispersion}
\end{equation}
where  $\bar{q}$ is a characteristic scale, and $\gamma$ is the dispersion exponent.\\
Power-law dispersions of this type arise in a broad variety of physical systems, including (but not restricted to) electronic materials~\cite{Neto2009,McCann2013} critical phenomena~\cite{RevModPhys.49.435,tauber2014critical,Kardar1986,PhysRevB.45.13047,PhysRevLett.35.1678}, fractional kinetic models~\cite{METZLER20001,caffarelli2006extension,PhysRevE.62.3135}, long-range interacting systems~\cite{PhysRevE.89.062120,PhysRevB.109.L020407}, magnonic excitations~\cite{FLORES2022414188,PhysRevB.102.144416}, and surface-wave dynamics~\cite{Mariani2008,landau1987fluid}. A brief overview of these physical realizations and their corresponding dispersion relations is provided in Appendix~\ref{app:Dispersion}. Here, the anomalous dispersion relation serves as the basis for constructing the dual thermodynamic description of the degree statistics.

\subsection{Thermodynamic Properties of the Dual System}
In constructing a duality between our non-equilibrium system, and an anomalous equilibrium system one has to introduce a characteristic temperature $T$, which is the fitting parameter presented in Eq.~\ref{Eq:pk}. 
This definition is consistent with the scaling structure of the 
energy spectrum and provides a natural thermodynamic interpretation 
of the avalanche network.\\
For such a system the equilibrium average occupation number is proved to be obtained using the Gibbs probability measure~\cite{huang2008statistical}:
\begin{equation}
\bar{n}_{\text{eq}}(q)=g_q\frac{\exp\left(-\beta \epsilon_q\right)}{Z},
\label{eq:barn}
\end{equation}
where $\beta\equiv \frac{1}{T}$, $g_q$ is the \textit{degeneracy} of state $q$, i.e. the number of the states with the same energy $\epsilon(q)$ and the partition function is given by
\begin{equation}
Z=\sum_qg_q\exp\left(-\beta\epsilon_q\right).
\end{equation}
The power-law relation is not only observed in the  energy spectrum, but also in the degeneracy, as follows (see~\cite{PhysRevE.66.056125, PhysRevLett.74.5153} for examples):
\begin{equation}
g_q=A(1+Bq^\alpha),
\label{Eq:degeneracy}
\end{equation}
where $\alpha$ is another exponent characterizing the degeneracy. We notice that the summation over $p$ can be transformed to an integral over $\epsilon$ using the \textit{density of states} in terms of energy $\epsilon$, which is given by
\begin{equation}
g(\epsilon)=g(q(\epsilon))\frac{dq}{d\epsilon}.
\end{equation}
This, when is combined with Eq.~\ref{Eq:AnDispersion} ($\frac{dq}{d\epsilon}=
\frac{\bar{q}}{\gamma}
\epsilon^{(1/\gamma)-1}$) gives rise to
\begin{equation}
g(\epsilon)=
A\left(\frac{\bar{k}}{\gamma}
\epsilon^{(1/\gamma)-1}
+
\frac{B\bar{k}^{\alpha+1}}{\gamma}
\epsilon^{[(1+\alpha)/\gamma]-1}\right).
\end{equation}

The partition function is then given by
\begin{equation}
Z\to\int\text{d}\epsilon g(\epsilon)\exp\left(-\beta\epsilon\right).
\label{Eq:ZInt}
\end{equation}
The duality is established here, since $\bar{n}_{\text{eq}}(k)$ is exactly the distribution function of degree of nodes given in Eq.~\ref{Eq:pk}:
\begin{equation}
\boxed{p(k)\equiv \left.\bar{n}_{\text{eq}}(q)\right|_{q\to k}}.
\end{equation}
From now on, using the above duality relation, we work with $k$ as the quantity of interest. Using the Eq.~\ref{Eq:ZInt}, the partition function in the $k$ space is found to be
\begin{equation}
Z=A\frac{\bar{k}}{\gamma}\beta^{-\frac{1+\alpha}{\gamma}}\left(\beta^{\alpha/\gamma}\Gamma\left[\frac{1}{\gamma}\right]+B\bar{k}^{\alpha}\Gamma\left[\frac{1+\alpha}{\gamma}\right]\right).
\end{equation}
One can use Eq.~\ref{eq:barn} for finding the generating function as follows:
\begin{equation}
G(\mu)\equiv \sum_k\bar{n}_ke^{-\mu k},
\end{equation}
so that
\begin{equation}
\langle k^n\rangle=(-1)^n\left.\frac{\partial^n}{\partial\mu^n}G(\mu)\right|_{\mu=0}.
\end{equation}
One then finds
\begin{equation}
G(\mu)\to\int\text{d}\epsilon g(\epsilon)e^{-\beta \epsilon -\mu \bar{k}\epsilon^{\frac{1}{\gamma}}}.
\end{equation}
$G(\mu)$ is then found to be proportional to Fox $H$-function:
\begin{equation}
G(\mu)=A\bar{k}\left(J_0+\frac{B\bar{k}^{\alpha+1}}{\gamma}J_{\alpha}\right),
\end{equation}
where
\begin{equation}
J_\alpha\equiv \frac{\beta^{-\frac{\alpha+1}{\gamma}}}{\gamma}H_{1,1}^{1,1}\left[\left.\frac{\mu\bar{k}}{\beta^{1/\gamma}}\right|\begin{matrix}
    (1-\frac{\alpha+1}{\gamma},\frac{1}{\gamma})\\
    (0,1)
\end{matrix}\right],
\end{equation}
is a Fox $H$-function.
Using this partition function, one can calculate all the statistical quantities, like the average energy, entropy, etc. Especially, having $Z$ in hand, one can calculate the average energy as follows 
\begin{equation}
\begin{split}
U&=-\frac{\partial}{\partial \beta}\ln Z\\
&=\frac{\beta^{\alpha/\gamma}\Gamma\left[1/\gamma\right]+(1+\alpha)B\bar{k}^\alpha\Gamma\left[(1+\alpha)/\gamma\right]}{\gamma(\beta^{1+\alpha/\gamma}\Gamma\left[1/\gamma\right]+\beta B\bar{k}^\alpha\Gamma\left[(1+\alpha)/\gamma\right])}
\end{split}
\end{equation}
Using this, one can obtain the specific heat $c_v\equiv \left(\frac{\partial U}{\partial T}\right)_N$. Note that for the limits $T\to 0,\infty$ ($\beta\equiv1/T\to 0,\infty$), we have:
\begin{equation}
\begin{split}
   & U|_{\beta\to 0}\to \frac{1+\alpha}{\gamma} T,\ c_v^{\beta\to 0}\to \frac{1+\alpha}{\gamma}\\
   & U|_{\beta\to \infty}\to T,\ c_v^{\beta\to \infty}\to 1.
\end{split}   
\end{equation}

\begin{figure*}[t]
  \centering
  \includegraphics[width=\textwidth]{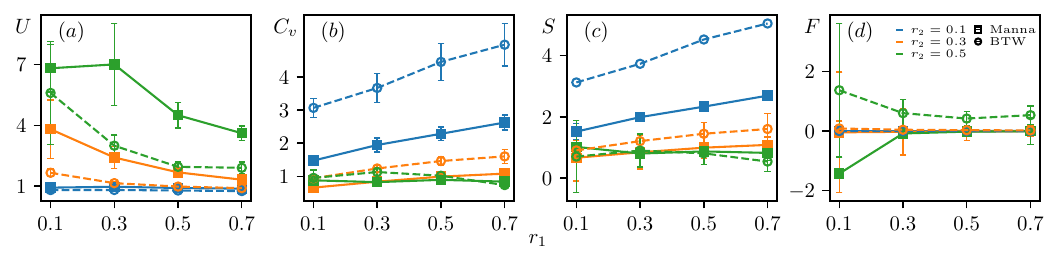}
  \caption{\justifying Effective thermodynamic quantities as functions of $r_1$ for the Manna (solid lines, filled pentagons) and BTW (dashed lines, open circles) models. Panels show (a) the internal energy $U$, (b) the heat capacity $C_v$, (c) the entropy $S$, and (d) the free energy $F$. Colors correspond to different values of $r_2$, as indicated in the legend of panel (d). The parameters $\alpha$, $T$, and $\gamma$ are obtained from the fitting of degree distribution in network size $N=5500$, and the error bars are computed by propagating their uncertainties.}
  \label{fig:thermo_Manna_BTW}
\end{figure*}

Noting that the free energy is $\mathcal{F}=-\frac{1}{\beta}\ln Z$, and $S=-\left(\frac{\partial}{\partial T}\mathcal{F}\right)_{N}$, we find that
\begin{equation}
\begin{split}
S
&=\frac{\partial}{\partial T}\left(T\ln Z\right)\\[1ex]
&=
\ln\!\Bigg[
A\frac{\bar{k}}{\gamma}
\Bigg(
\Gamma\!\left(\frac1\gamma\right)T^{1/\gamma}
+
B\bar{k}^{\alpha}
\Gamma\!\left(\frac{1+\alpha}{\gamma}\right)
T^{(1+\alpha)/\gamma}
\Bigg)
\Bigg]
\\[1ex]
&\quad+
\frac{
\frac1\gamma
\Gamma\!\left(\frac1\gamma\right)T^{1/\gamma}
+
\frac{1+\alpha}{\gamma}
B\bar{k}^{\alpha}
\Gamma\!\left(\frac{1+\alpha}{\gamma}\right)
T^{(1+\alpha)/\gamma}
}{
\Gamma\!\left(\frac1\gamma\right)T^{1/\gamma}
+
B\bar{k}^{\alpha}
\Gamma\!\left(\frac{1+\alpha}{\gamma}\right)
T^{(1+\alpha)/\gamma}
}.
\end{split}
\end{equation}
That for the limits $T\to 0,\infty$ ($\beta\equiv1/T\to 0,\infty$), we have:
\begin{equation}
\begin{split}
S(\beta \to 0)
&= \left(\frac{1+\alpha}{\gamma}\right)\left(\ln T+1\right)+ cte, \\[1ex]
S(\beta \to \infty)
&= \frac{1}{\gamma}\ln T + cte.
\end{split}
\end{equation}
Figure~\ref{fig:thermo_Manna_BTW} displays the thermodynamic quantities of the dual system for the Manna and BTW models. For each lattice, the fitting parameters $\alpha$, $T$, and $\gamma$---derived from the degree distribution (Eq.~\ref{Eq:pk})---were substituted into the previously derived thermodynamic relations. The uncertainties associated with $\alpha$, $T$, and $\gamma$ were propagated to these quantities, and the resulting error bars are shown in the figure. The two models display the similar qualitative behavior. As a function of $r_1$, and for all values of $r_2$, the internal energy $U$ [panel (a)] and the heat capacity $C_v$ [panel (b)] decrease, the entropy $S$ [panel (c)] increases, and the Helmholtz free energy $F$ [panel (d)] tends to a constant value close to zero. The dependence on $r_2$ is different. With increasing $r_2$, $U$ increases, while $C_v$ and $S$ decrease. The free energy $F$ is nearly independent of $r_2$. Since $F=U-TS$, the near constancy of $F$ means that the changes in $U$ and in $TS$ largely compensate each other.

The trends with $r_2$ are consistent with the structural crossover discussed in the previous sections. Increasing $r_2$ moves the networks from the dense regime, characterized by a high mean degree, small-world behavior and weak modularity, to the sparse regime, characterized by a low mean degree, regular behavior and strong modularity. The decrease of $S$ in this direction indicates a narrower range of accessible degree configurations, in line with the more regular and constrained organization of the sparse networks. The dependence on $r_1$ is weaker in the structural measures: the clustering coefficient and the modularity are essentially insensitive to $r_1$, and the ASP exponent changes only moderately. The thermodynamic quantities are more sensitive to $r_1$, so they appear to probe features of the degree distribution that the other measures do not resolve.

\section{Concluding Remarks}\label{sec:conclusions}
This research paper is devoted to mapping sandpiles to complex networks. To this end, a mapping is proposed based on the local activities of the nodes. Two factors are considered: the similarity of the activities of nodes, and the dynamical correlation between nodes. Two external parameters $\mathcal{R}=(r_1,r_2)$ control the density of links in the dual complex network, and the third, finite-size parameter is the network size $N$. Many network metrics were considered and analyzed, including community structure, average shortest-path length, degree distribution, betweenness centrality, clustering coefficient, assortativity, and degree-associated Shannon entropy. We further introduced a dual thermodynamic description to examine the network structure from a complementary perspective.

The main findings are collected in Table~\ref{tab:main_results}. Raising the filtration parameters drives the networks from a small-world topology with low modularity in the dense regime, $\mathcal{R}=(0.1,0.1)$, toward a more regular, highly modular topology in the sparse regime, $\mathcal{R}=(0.7,0.7)$. In the dense regime the average shortest-path length grows logarithmically, $\mathrm{ASP}\simeq\eta\ln N$ with $\eta\simeq0.13\to0.14$, the average degree scales as $\langle k\rangle\propto N^{0.9}$ (so $E\sim N^{1.9}$), and the modularity is very low ($Q\simeq0.01$--$0.02$). In the sparse regime the shortest-path length instead follows a power law, $\mathrm{ASP}\propto N^{\eta}$ with $\eta\simeq0.30\to0.29$, the average degree grows only as $\langle k\rangle\propto N^{0.1}$ (so $E\sim N^{1.1}$), and the modularity rises to $Q\simeq0.29\to0.44$. The number of communities grows as $N_{\mathrm C}\propto N^{\delta}$ with $\delta\simeq0.96\to0.99$ in the dense regime and $\delta\simeq1.12\to1.15$ in the sparse regime. The degree distributions are peaked in both regimes and are well described by the generalized Gaussian form of Eq.~\ref{Eq:pk}, and the degree-associated Shannon entropy follows $\mathcal{S}_{\mathrm{sh}}\simeq\ln N+c$ in both. The thermodynamic entropy mirrors the topological crossover: it is high in the dense regime ($S_{\mathrm{th}}\simeq2\to5$) and close to zero in the sparse regime. All reported exponents are effective estimates over the investigated range of network sizes.

One especially notable difference between the BTW and Manna networks, found with a fixed lattice, lies in their assortativity, particularly in the sparse regime. In the dense regime, both models have similarly low modularity, and their assortativity coefficients grow in a comparable way as the network size increases. This suggests that strong connectivity masks many of the differences between the underlying dynamics. The sparse regime, however, separates the two models clearly: Manna networks keep a positive assortativity that is nearly independent of size, whereas the assortativity of BTW networks rises as the networks grow. Hence, even though both ensembles are highly modular in the sparse regime, their degree--degree correlations develop differently with size. Manna dynamics yield relatively stable assortative correlations, while the deterministic BTW dynamics produce increasingly strong ones. Assortativity therefore serves as a further structural marker for telling the network representations of the two sandpile models apart, adding to the distinctions already seen in modularity and other topological properties.

\begin{table*}[!ht]
\centering
\caption{\justifying
Summary of the principal structural properties and scaling relations
of the avalanche-induced networks in the dense and sparse regimes.
Here, $N$ is the number of nodes in an avalanche-induced network,
$E$ is the number of edges, $N_{\mathrm C}$ is the number of
communities, and $\langle k\rangle$ is the average degree.
The reported scaling exponents are effective estimates over the
investigated network-size range.
}
\label{tab:main_results}
\renewcommand{\arraystretch}{1.45}
\setlength{\tabcolsep}{5pt}
\begin{tabular}{p{0.25\textwidth} p{0.33\textwidth} p{0.33\textwidth}}
\hline
\textbf{Structural property}
&
\textbf{Dense regime}
$\boldsymbol{\mathcal{R}=(0.1,0.1)}$
&
\textbf{Sparse regime}
$\boldsymbol{\mathcal{R}=(0.7,0.7)}$
\\
\hline

Network construction
&
Lower link-retention threshold.
&
Higher link-retention threshold.
\\

Network Universality
&
low modular, small world
&
high modular, regular network
\\

Average shortest-path length
&
$\mathrm{ASP}\simeq\eta\ln N$,
$\eta\simeq0.13 \to 0.14$.
&
$\mathrm{ASP}\propto N^\eta$,
$\eta\simeq 0.30 \to 0.29$.
\\

Number of communities
&
$N_{\mathrm C}\propto N^\delta$,
$\delta\simeq 0.96 \to 0.99$.
&
$N_{\mathrm C}\propto N^\delta$,
$\delta\simeq1.12 \to 1.15$.
\\

Average degree
&
$\langle k\rangle\propto N^\zeta$,
$\zeta\simeq0.9$.
&
$\langle k\rangle\propto N^\zeta$,
$\zeta\simeq0.1$.
\\

Number of edges
&
$E\propto N^{1+\zeta}\sim N^{1.9}$.
&
$E\propto N^{1+\zeta}\sim N^{1.1}$.
\\

Edge density
&
$\rho=\dfrac{2E}{N(N-1)}
=\dfrac{\langle k\rangle}{N-1}
\sim N^{-0.1} \to 1$.
&
$\rho=\dfrac{2E}{N(N-1)}
=\dfrac{\langle k\rangle}{N-1}
\sim N^{-0.9} \to 0$.
\\

Clustering coefficient ($lc$)
&
$0.5$--$1$, peak \ point $\simeq$ $0.6$.
&
$0.4$--$1$, peak \ point $\simeq$ $0.5$.
\\

Modularity ($Q$)
&
Low-modularity ($0.01 \to 0.02$).
&
High Modularity ($0.29 \to 0.44$).
\\

Degree distribution
&
Peaked distributions: GGD fit Eq.~\ref{Eq:pk}.
&
Peaked distributions: GGD fit Eq.~\ref{Eq:pk}.
\\

Shannon entropy ($\mathcal{S}_{\mathrm{sh}}$)
&
$\mathcal{S}_{\mathrm{sh}}\simeq\ln N+c$.
&
$\mathcal{S}_{\mathrm{sh}}\simeq\ln N+c$.
\\

Thermodynamic entropy
&
high value ($S_{\mathrm{th}} \simeq 2 \to 5$).
&
low value ($S_{\mathrm{th}} \simeq 0$)
\\

\hline
\end{tabular}
\end{table*}

\appendix
\renewcommand{\thefigure}{A\arabic{figure}}
\renewcommand{\thetable}{A\arabic{table}}
\setcounter{figure}{0}
\setcounter{table}{0}
\section{Anomalous Dispersion Relations}
\label{app:Dispersion}

Power-law dispersion relations of the general form
\begin{equation}
\epsilon(k)\propto k^{\gamma},
\end{equation}
arise in a wide variety of physical systems spanning condensed matter physics, critical phenomena, nonequilibrium dynamics, and systems with nonlocal interactions. Although the mathematical form is universal, the underlying physical mechanisms responsible for the exponent $\gamma$ vary considerably from one class of systems to another.

Table~\ref{tab:anomalous_dispersion} summarizes representative examples of systems exhibiting such anomalous dispersion relations. These examples may be broadly classified according to the physical origin of the power-law behavior, as outlined below.

\begin{itemize}

\item[(I)] \textbf{Electronic systems with unconventional band structures.}
Power-law dispersions naturally emerge in electronic materials possessing symmetry-protected band crossings. For example, Dirac materials exhibit a linear spectrum, whereas bilayer and multilayer graphene display quadratic or higher-order dispersions depending on the stacking geometry and the number of layers~\cite{Neto2009,McCann2013}.

\item[(II)] \textbf{Dynamic critical phenomena.}
Near continuous phase transitions, the absence of a characteristic length scale gives rise to dynamic scaling, where the characteristic frequency satisfies $\omega\propto k^{z}$. The exponent $z$ depends on the dynamic universality class and appears in systems such as Model A, Model B, directed percolation, and the Kardar--Parisi--Zhang (KPZ) universality class~\cite{RevModPhys.49.435,tauber2014critical,Kardar1986}.

\item[(III)] \textbf{Fractional dynamics.}
Nonlocal kinetic operators generate fractional dispersion relations characterized by noninteger exponents. Typical examples include Lévy transport, fractional diffusion equations, and fractional quantum mechanics, where the fractional Laplacian leads directly to $\epsilon(k)\propto k^{\alpha}$~\cite{METZLER20001,caffarelli2006extension,PhysRevE.62.3135}.

\item[(IV)] \textbf{Long-range interacting systems.}
In systems with algebraically decaying interactions,
$J(r)\sim r^{-d-\sigma}$,
the low-energy spectrum frequently acquires an anomalous power-law dependence on momentum. Depending on the microscopic model, the resulting dispersion scales as either $k^{\sigma}$ or $k^{\sigma/2}$~\cite{PhysRevE.89.062120,PhysRevB.109.L020407}.

\item[(V)] \textbf{Quantum critical metals.}
Within the Hertz--Millis framework, collective modes near a quantum critical point obey
$\omega\propto k^{z}$,
where the dynamic exponent depends on the nature of the instability. Typical examples include itinerant antiferromagnets ($z=2$) and itinerant ferromagnets ($z=3$)~\cite{PhysRevB.45.13047}.

\item[(VI)] \textbf{Lifshitz criticality.}
At a Lifshitz point, the conventional quadratic contribution disappears and the leading excitation spectrum becomes quartic,
$\epsilon(k)\propto k^{4}$.
Such behavior is encountered in modulated magnetic phases and Brazovskii-type systems~\cite{PhysRevLett.35.1678}.

\item[(VII)] \textbf{Spin-wave excitations.}
Magnon spectra exhibit different power-law forms depending on the magnetic order. Conventional ferromagnets possess quadratic dispersions, whereas antiferromagnets display linear spectra. More complex magnetic systems, including frustrated magnets and magnetic interfaces, may exhibit effective noninteger dispersion exponents resulting from competing interactions or temperature effects~\cite{FLORES2022414188,PhysRevB.102.144416}.

\item[(VIII)] \textbf{Surface and elastic waves.}
Power-law dispersions are also common in continuum systems. Representative examples include flexural phonons, capillary waves, and gravity waves, whose characteristic frequencies scale as $k^2$, $k^{3/2}$, and $k^{1/2}$, respectively~\cite{Mariani2008,landau1987fluid}.

\end{itemize}

\begin{table*}[!ht]
\centering
\caption{Representative physical systems exhibiting anomalous power-law dispersion relations of the form
$\epsilon(k)\propto k^{\gamma}$. The systems are grouped according to the physical mechanism responsible for the anomalous dispersion.}
\label{tab:anomalous_dispersion}

\begin{tabular}{
>{\raggedright\arraybackslash}p{4.5cm}
>{\raggedright\arraybackslash}p{5.8cm}
c
>{\raggedright\arraybackslash}p{1.2cm}
}
\toprule
\textbf{Physical origin} &
\textbf{Representative examples} &
\textbf{Dispersion} &
\textbf{References} \\
\midrule

Electronic band structures
&
Dirac particles, bilayer graphene, ABC multilayer graphene
&
$k$, $k^{2}$, $k^{N}$
&
\cite{Neto2009,McCann2013}
\\[2mm]

Dynamic critical phenomena
&
Model A, Model B, KPZ universality class, directed percolation
&
$k^{z}$
&
\cite{RevModPhys.49.435,Kardar1986,tauber2014critical}
\\[2mm]

Fractional dynamics
&
Fractional Laplacian, Lévy flights, fractional Schrödinger equation
&
$k^{\alpha}$
&
\cite{METZLER20001,caffarelli2006extension,PhysRevE.62.3135}
\\[2mm]

Long-range interacting systems
&
Long-range Ising, XY, and Heisenberg models
&
$k^{\sigma}$ (or $k^{\sigma/2}$)
&
\cite{PhysRevE.89.062120,PhysRevB.109.L020407}
\\[2mm]

Quantum critical metals
&
Itinerant ferromagnets and antiferromagnets
&
$k^{z}$
&
\cite{PhysRevB.45.13047}
\\[2mm]

Lifshitz criticality
&
Lifshitz points and Brazovskii-type systems
&
$k^{4}$
&
\cite{PhysRevLett.35.1678}
\\[2mm]

Magnonic systems
&
Ferromagnets, antiferromagnets, frustrated magnets, magnetic interfaces
&
$k$, $k^{2}$, noninteger
&
\cite{FLORES2022414188,PhysRevB.102.144416}
\\[2mm]

Surface and elastic waves
&
Gravity waves, capillary waves, flexural phonons
&
$k^{1/2}$, $k^{3/2}$, $k^{2}$
&
\cite{landau1987fluid,Mariani2008}
\\

\bottomrule
\end{tabular}
\end{table*}

\section{Other Network Measures}~\label{SEC:Measures}
In this section we focus on the other network observables.

\subsection{Closeness Centrality}\label{SEC:closeness}
Closeness centrality characterizes the accessibility of a node in a network
through its shortest-path distances to the other reachable nodes
\cite{FREEMAN1978215, newman2018networks}. For a node $i$, it is defined as the inverse of
the average geodesic distance from $i$ to the nodes in its connected
component,
\begin{equation}
C_i =
\frac{n_i-1}
{\displaystyle\sum_{\substack{j\in C_i\\j\neq i}} d(i,j)},
\label{eq:closeness}
\end{equation}
where $d(i,j)$ is the shortest-path distance between nodes $i$ and $j$,
$C_i$ denotes the connected component containing node $i$, and $n_i$ is the
number of nodes in that component. In our analysis, closeness centrality is
calculated using the \texttt{graph-tool} implementation
\texttt{gt.closeness(G)} with its default normalization. For disconnected
networks, the normalization is therefore performed with respect to the size
of the component accessible from the corresponding node
\cite{peixoto2026graphtool}.\\
A large value of $C_i$ indicates that node $i$ can reach the other nodes in
its component through relatively short paths, whereas a small value
corresponds to a larger average distance. Consequently, closeness provides
a measure of the global accessibility of individual nodes and complements
degree-based measures, which characterize only the local connectivity. In
networks with a compact and highly connected structure, nodes generally
exhibit larger closeness values, while the removal of links and the
resulting increase in typical path lengths tend to shift the distribution
toward smaller values. Because the avalanche-induced networks may contain
multiple connected components, the closeness distribution also reflects the
component structure generated by the thresholding procedure.\\
\begin{figure*}[!ht]
    \centering
        \includegraphics[width=\textwidth]{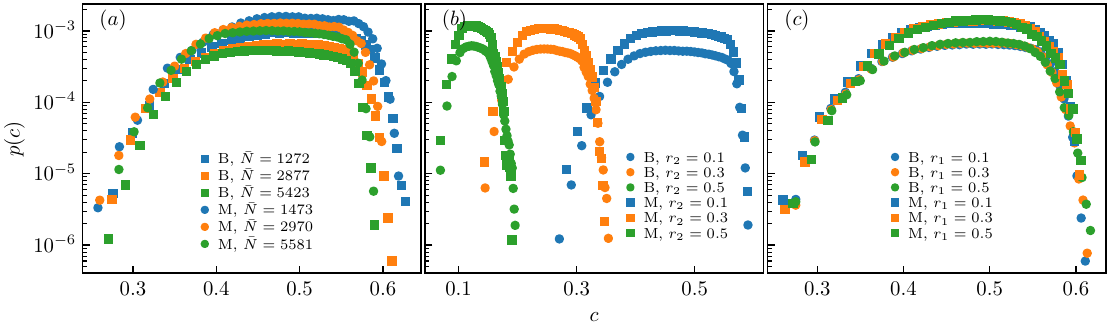}
    \caption{\justifying
    Normalized closeness-centrality distributions for the Manna and BTW models. (a) Distributions for a fixed control parameter, $\mathcal{R}=(0.1,0.1)$, and different average network sizes, $\bar{N}$. (b) Distributions for fixed average network sizes, $\bar{N}=5581$ (Manna) and $\bar{N}=5423$ (BTW), with $r_1=0.1$ and varying $r_2$. (c) Distributions for fixed average network sizes, $\bar{N}=2970$ (Manna) and $\bar{N}=2877$ (BTW), with $r_2=0.1$ and varying $r_1$.}
    \label{fig:closeness}
\end{figure*}
As shown in Fig.~\ref{fig:closeness}, the closeness-centrality distributions for the Manna and BTW networks are examined as functions of network size and the control parameters. Panel (a) illustrates the evolution of the distribution with increasing average network size at fixed $\mathcal{R}=(0.1,0.1)$, while panels (b) and (c) show the effects of varying $r_2$ and $r_1$, respectively, at approximately fixed average network sizes. These comparisons allow us to assess how the microscopic toppling rules and the network filtering parameters influence the global accessibility of nodes.

\subsection{Eigenvector Centrality}~\label{SEC:eigenvector}
Eigenvector centrality provides a measure of the structural importance of
nodes by taking into account not only the number of their connections but
also the centrality of the nodes to which they are connected
\cite{bonacich1987power,newman2018networks}. In contrast to degree centrality,
which assigns importance based solely on the number of links, eigenvector
centrality gives larger weight to connections with other highly connected
or structurally important nodes. It is therefore particularly useful for
identifying nodes that occupy influential positions within the global
connectivity structure of a network.\\
\begin{figure*}[!t]
    \centering
        \includegraphics[width=\textwidth]{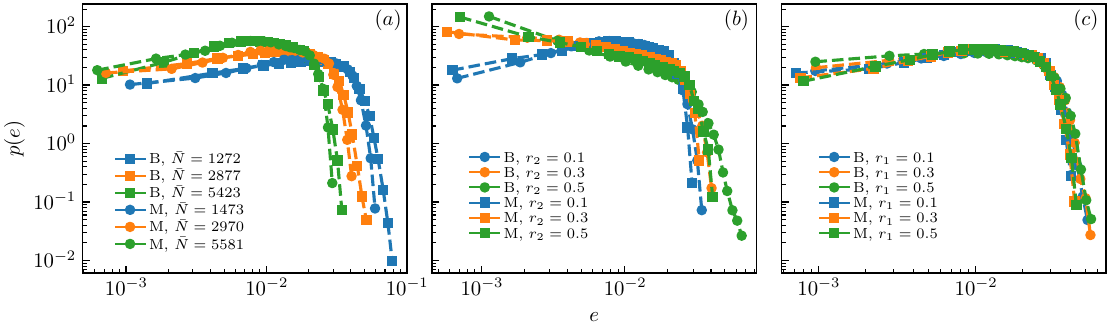}
    \caption{\justifying
    Normalized eigenvector-centrality distributions for the Manna and BTW models. (a) Distributions for a fixed control parameter, $\mathcal{R}=(0.1,0.1)$, and different average network sizes, $\bar{N}$. (b) Distributions for fixed average network sizes, $\bar{N}=5581$ (Manna) and $\bar{N}=5423$ (BTW), with $r_1=0.1$ and varying $r_2$. (c) Distributions for fixed average network sizes, $\bar{N}=2970$ (Manna) and $\bar{N}=2877$ (BTW), with $r_2=0.1$ and varying $r_1$.}
    \label{fig:eigenvector}
\end{figure*}
For an undirected network with adjacency matrix $A$, the eigenvector
centrality $e_i$ of node $i$ is defined through the eigenvalue equation
\begin{equation}
\sum_j A_{ij}e_j = \lambda e_i,
\end{equation}
or, equivalently,
\begin{equation}
A\mathbf{e}=\lambda\mathbf{e},
\end{equation}
where $\lambda$ is the eigenvalue associated with the eigenvector
$\mathbf{e}$. The centrality values are conventionally taken from the
eigenvector corresponding to the largest eigenvalue. Consequently, a node
has a high eigenvector centrality when it is connected to other nodes that
are themselves structurally important. This recursive definition makes
eigenvector centrality sensitive to the global organization of the network,
rather than only to local connectivity.\\
In the present work, eigenvector centrality is calculated for each
avalanche-induced network using the implementation
\texttt{gt.eigenvector(G, max\_iter=750)}. The resulting centrality values
are then used to characterize the distribution of structural influence
among the vertices. As with the other centrality measures considered here,
we analyze the normalized eigenvector-centrality distributions for
different network sizes and for different values of the control parameters
$\mathcal{R}=(r_1,r_2)$.\\
Figure~\ref{fig:eigenvector} shows the corresponding eigenvector-centrality
distributions for the Manna and BTW models. Panel (a) presents the
distributions for fixed $\mathcal{R}=(0.1,0.1)$ and different average
network sizes $\bar{N}$. Panels (b) and (c) examine the effect of the
control parameters at approximately fixed network size by varying $r_2$
at fixed $r_1=0.1$ and varying $r_1$ at fixed $r_2=0.1$, respectively.
The comparison of these distributions provides information on how the
global connectivity hierarchy changes with network size and with the
network-construction parameters, and also allows us to assess differences
between the deterministic BTW and stochastic Manna dynamics.\\

\clearpage
\pagestyle{plain}
\bibliography{refs}

@article{Zou2019,
  author  = {Zou, Yong and Donner, Reik V. and Marwan, Norbert
             and Donges, Jonathan F. and Kurths, J{\"u}rgen},
  title   = {Complex network approaches to nonlinear time
             series analysis},
  journal = {Physics Reports},
  volume  = {787},
  pages   = {1--97},
  year    = {2019},
  doi     = {10.1016/j.physrep.2018.10.005}
}

@article{Newman2003Mixing,
  author = {Newman, M. E. J.},
  title = {Mixing Patterns in Networks},
  journal = {Physical Review E},
  volume = {67},
  number = {2},
  pages = {026126},
  year = {2003},
  doi = {10.1103/PhysRevE.67.026126}
}

@article{Newman2002Assortative,
  author = {Newman, M. E. J.},
  title = {Assortative Mixing in Networks},
  journal = {Physical Review Letters},
  volume = {89},
  number = {20},
  pages = {208701},
  year = {2002},
  doi = {10.1103/PhysRevLett.89.208701}
}

@article{ClausetNewmanMoore2004,
  author = {Clauset, Aaron and Newman, M. E. J. and Moore, Cristopher},
  title = {Finding community structure in very large networks},
  journal = {Physical Review E},
  volume = {70},
  number = {6},
  pages = {066111},
  year = {2004},
  doi = {10.1103/PhysRevE.70.066111}
}

@article{KarrerNewman2011,
  author  = {Karrer, Brian and Newman, M. E. J.},
  title   = {Stochastic blockmodels and community structure in networks},
  journal = {Physical Review E},
  volume  = {83},
  number  = {1},
  pages   = {016107},
  year    = {2011},
  doi     = {10.1103/PhysRevE.83.016107}
}

@article{Peixoto2014,
  author  = {Peixoto, Tiago P.},
  title   = {Hierarchical Block Structures and High-Resolution
             Model Selection in Large Networks},
  journal = {Physical Review X},
  volume  = {4},
  number  = {1},
  pages   = {011047},
  year    = {2014},
  doi     = {10.1103/PhysRevX.4.011047}
}

@article{Peixoto2017,
  author  = {Peixoto, Tiago P.},
  title   = {Nonparametric Bayesian Inference of the Microcanonical
             Stochastic Block Model},
  journal = {Physical Review E},
  volume  = {95},
  number  = {1},
  pages   = {012317},
  year    = {2017},
  doi     = {10.1103/PhysRevE.95.012317}
}

@book{CoverThomas2006,
  author    = {Cover, Thomas M. and Thomas, Joy A.},
  title     = {Elements of Information Theory},
  edition   = {2},
  publisher = {Wiley},
  year      = {2006}
}

@article{ErdosRenyi1959,
  author  = {Erd\H{o}s, P. and R\'enyi, A.},
  title   = {On random graphs {I}},
  journal = {Publ. Math. Debrecen},
  volume  = {6},
  pages   = {290--297},
  year    = {1959}
}

@article{bullmore2011brain,
  title={Brain graphs: graphical models of the human brain connectome},
  author={Bullmore, Edward T and Bassett, Danielle S},
  journal={Annual review of clinical psychology},
  volume={7},
  number={1},
  pages={113--140},
  year={2011},
  publisher={Annual Reviews}
}

@article{WattsStrogatz1998,
  author  = {Watts, Duncan J. and Strogatz, Steven H.},
  title   = {Collective Dynamics of {Small-World} Networks},
  journal = {Nature},
  volume  = {393},
  pages   = {440--442},
  year    = {1998},
  doi     = {10.1038/30918}
}

@article{CohenHavlin2003,
  author  = {Cohen, Reuven and Havlin, Shlomo},
  title   = {Scale-Free Networks Are Ultrasmall},
  journal = {Physical Review Letters},
  volume  = {90},
  number  = {5},
  pages   = {058701},
  year    = {2003},
  doi     = {10.1103/PhysRevLett.90.058701}
}

@article{BollobasRiordan2004,
  author  = {Bollob{\'a}s, B{\'e}la and Riordan, Oliver},
  title   = {The Diameter of a Scale-Free Random Graph},
  journal = {Combinatorica},
  volume  = {24},
  number  = {1},
  pages   = {5--34},
  year    = {2004},
  doi     = {10.1007/s00493-004-0002-2}
}

@article{SongHavlinMakse2005,
  author  = {Song, Chaoming and Havlin, Shlomo and Makse, Hern{\'a}n A.},
  title   = {Self-Similarity of Complex Networks},
  journal = {Nature},
  volume  = {433},
  pages   = {392--395},
  year    = {2005},
  doi     = {10.1038/nature03248}
}

@article{Vazquez2026,
  title={The number of communities in real networks grows as a power law of their size},
  author={Vazquez, Alexei},
  journal={arXiv preprint arXiv:2609.18962},
  year={2026}
}

@article{Fronczak2004,
  author  = {Fronczak, Agata and Fronczak, Piotr and Ho{\l}yst, Janusz A.},
  title   = {Average path length in random networks},
  journal = {Physical Review E},
  volume  = {70},
  pages   = {056110},
  year    = {2004},
  doi     = {10.1103/PhysRevE.70.056110}
}

@article{ZamoraLopez2019,
  author  = {Zamora-L{\'o}pez, Gorka and Brasselet, Romain},
  title   = {Sizing complex networks},
  journal = {Communications Physics},
  volume  = {2},
  pages   = {144},
  year    = {2019},
  doi     = {10.1038/s42005-019-0239-0}
}

@article{doi:10.1142/S0129183105008412,
author = {Shapoval, A. B. and Shnirman, M. G.},
title = {CROSSOVER PHENOMENON AND UNIVERSALITY: FROM RANDOM WALK TO DETERMINISTIC SAND-PILES THROUGH RANDOM SAND-PILES},
journal = {International Journal of Modern Physics C},
volume = {16},
number = {12},
pages = {1893-1907},
year = {2005},
doi = {10.1142/S0129183105008412},
URL = { 
        https://doi.org/10.1142/S0129183105008412
},
eprint = { 
        https://doi.org/10.1142/S0129183105008412
}
}

@article{PhysRevE.103.032304,
  title = {Self-organized criticality in neural networks from activity-based rewiring},
  author = {Landmann, Stefan and Baumgarten, Lorenz and Bornholdt, Stefan},
  journal = {Phys. Rev. E},
  volume = {103},
  issue = {3},
  pages = {032304},
  numpages = {8},
  year = {2021},
  month = {Mar},
  publisher = {American Physical Society},
  doi = {10.1103/PhysRevE.103.032304},
  url = {https://link.aps.org/doi/10.1103/PhysRevE.103.032304}
}

@Article{dynamics1020011,
AUTHOR = {Tadić, Bosiljka and Melnik, Roderick},
TITLE = {Self-Organised Critical Dynamics as a Key to Fundamental Features of Complexity in Physical, Biological, and Social Networks},
JOURNAL = {Dynamics},
VOLUME = {1},
YEAR = {2021},
NUMBER = {2},
PAGES = {181--197},
URL = {https://www.mdpi.com/2673-8716/1/2/11},
ISSN = {2673-8716},
DOI = {10.3390/dynamics1020011}
}

@article{tebaldi1999multifractal,
  title={Multifractal scaling in the Bak-Tang-Wiesenfeld sandpile and edge events},
  author={Tebaldi, Claudio and De Menech, Mario and Stella, Attilio L},
  journal={Physical review letters},
  volume={83},
  number={19},
  pages={3952},
  year={1999},
  publisher={APS}
}

@article{https://doi.org/10.1155/2017/9212538,
author = {Gromov, Vasilii A. and Migrina, Anastasia M.},
title = {A Language as a Self-Organized Critical System},
journal = {Complexity},
volume = {2017},
number = {1},
pages = {9212538},
doi = {https://doi.org/10.1155/2017/9212538},
url = {https://onlinelibrary.wiley.com/doi/abs/10.1155/2017/9212538},
eprint = {https://onlinelibrary.wiley.com/doi/pdf/10.1155/2017/9212538},
year = {2017}
}

@article{PhysRevE.92.042814,
  title = {Modeling financial markets by self-organized criticality},
  author = {Biondo, Alessio Emanuele and Pluchino, Alessandro and Rapisarda, Andrea},
  journal = {Phys. Rev. E},
  volume = {92},
  issue = {4},
  pages = {042814},
  numpages = {9},
  year = {2015},
  month = {Oct},
  publisher = {American Physical Society},
  doi = {10.1103/PhysRevE.92.042814},
  url = {https://link.aps.org/doi/10.1103/PhysRevE.92.042814}
}

@article{lu1991avalanches,
  title={Avalanches and the distribution of solar flares},
  author={Lu, Edward T and Hamilton, Russell J},
  journal={Astrophysical Journal, Part 2-Letters (ISSN 0004-637X), vol. 380, Oct. 20, 1991, p. L89-L92.},
  volume={380},
  pages={L89--L92},
  year={1991}
}

@article{PhysRevLett.74.5153,
  title = {Waves and Solitons in the Continuum Limit of the Calogero-Sutherland Model},
  author = {Polychronakos, Alexios P.},
  journal = {Phys. Rev. Lett.},
  volume = {74},
  issue = {26},
  pages = {5153--5157},
  numpages = {0},
  year = {1995},
  month = {Jun},
  publisher = {American Physical Society},
  doi = {10.1103/PhysRevLett.74.5153},
  url = {https://link.aps.org/doi/10.1103/PhysRevLett.74.5153}
}

@article{PhysRevE.66.056125,
  title = {Statistical mechanics in the context of special relativity},
  author = {Kaniadakis, G.},
  journal = {Phys. Rev. E},
  volume = {66},
  issue = {5},
  pages = {056125},
  numpages = {17},
  year = {2002},
  month = {Nov},
  publisher = {American Physical Society},
  doi = {10.1103/PhysRevE.66.056125},
  url = {https://link.aps.org/doi/10.1103/PhysRevE.66.056125}
}

@article{GOH200372,
title = {Packet transport and load distribution in scale-free network models},
journal = {Physica A: Statistical Mechanics and its Applications},
volume = {318},
number = {1},
pages = {72-79},
year = {2003},
note = {STATPHYS - Kolkata IV},
issn = {0378-4371},
doi = {https://doi.org/10.1016/S0378-4371(02)01407-3},
url = {https://www.sciencedirect.com/science/article/pii/S0378437102014073},
author = {K.-I. Goh and B. Kahng and D. Kim}}

@article{barthelemy2004betweenness,
  title={Betweenness centrality in large complex networks},
  author={Barthelemy, Marc},
  journal={The European physical journal B},
  volume={38},
  number={2},
  pages={163--168},
  year={2004},
  publisher={Springer}
}

@article{PhysRevLett.87.278701,
  title = {Universal Behavior of Load Distribution in Scale-Free Networks},
  author = {Goh, K.-I. and Kahng, B. and Kim, D.},
  journal = {Phys. Rev. Lett.},
  volume = {87},
  issue = {27},
  pages = {278701},
  numpages = {4},
  year = {2001},
  month = {Dec},
  publisher = {American Physical Society},
  doi = {10.1103/PhysRevLett.87.278701},
  url = {https://link.aps.org/doi/10.1103/PhysRevLett.87.278701}
}

@article{bonacich1987power,
  title={Power and centrality: A family of measures},
  author={Bonacich, Phillip},
  journal={American Journal of Sociology},
  volume={92},
  number={5},
  pages={1170--1182},
  year={1987},
  publisher={University of Chicago Press},
  doi = {https://doi.org/10.1086/228631},
  url = {https://doi.org/10.1086/228631}
}

@misc{peixoto2026graphtool,
  author       = {Peixoto, Tiago P.},
  title        = {graph-tool: Efficient Network Analysis and Graph
                  Drawing},
  year         = {2026},
  howpublished = {\url{https://graph-tool.skewed.de/}},
  note         = {Version 3.6}
}

@book{newman2018networks,
  title={Networks},
  author={Newman, Mark},
  year={2018},
  publisher={Oxford university press}
}

@article{FREEMAN1978215,
title = {Centrality in social networks conceptual clarification},
journal = {Social Networks},
volume = {1},
number = {3},
pages = {215-239},
year = {1978},
issn = {0378-8733},
doi = {https://doi.org/10.1016/0378-8733(78)90021-7},
url = {https://www.sciencedirect.com/science/article/pii/0378873378900217},
author = {Linton C. Freeman}
}

@book{huang2008statistical,
  title={Statistical mechanics},
  author={Huang, Kerson},
  year={2008},
  publisher={John Wiley \& Sons}
}

@article{newman2003structure,
  author  = {Newman, M. E. J.},
  title   = {The Structure and Function of Complex Networks},
  journal = {SIAM Review},
  volume  = {45},
  number  = {2},
  pages   = {167--256},
  year    = {2003},
  URL = {https://doi.org/10.1137/S003614450342480},
  doi     = {10.1137/S003614450342480}
}

@article{Kardar1986,
doi = {10.1088/0022-3719/19/34/019},
url = {https://doi.org/10.1088/0022-3719/19/34/019},
year = {1986},
month = {dec},
publisher = {},
volume = {19},
number = {34},
pages = {6825},
author = {Zhong-Ying Chen and M Kardar},
title = {Elastic antiferromagnets on a triangular lattice},
journal = {Journal of Physics C: Solid State Physics}
}

@book{landau1987fluid,
  title={Fluid Mechanics: Volume 6},
  author={Landau, L.D. and Lifshitz, E.M.},
  number={v. 6},
  isbn={9780080570730},
  url={https://books.google.co.uk/books?id=eVKbCgAAQBAJ},
  year={1987},
  publisher={Butterworth-Heinemann}
}

@article{Mariani2008,
  title = {Flexural Phonons in Free-Standing Graphene},
  author = {Mariani, Eros and von Oppen, Felix},
  journal = {Phys. Rev. Lett.},
  volume = {100},
  issue = {7},
  pages = {076801},
  numpages = {4},
  year = {2008},
  month = {Feb},
  publisher = {American Physical Society},
  doi = {10.1103/PhysRevLett.100.076801},
  url = {https://link.aps.org/doi/10.1103/PhysRevLett.100.076801}
}

@article{McCann2013,
doi = {10.1088/0034-4885/76/5/056503},
url = {https://doi.org/10.1088/0034-4885/76/5/056503},
year = {2013},
month = {apr},
publisher = {IOP Publishing},
volume = {76},
number = {5},
pages = {056503},
author = {McCann, Edward and Koshino, Mikito},
title = {The electronic properties of bilayer graphene},
journal = {Reports on Progress in Physics}
}

@article{Neto2009,
  title = {The electronic properties of graphene},
  author = {Castro Neto, A. H. and Guinea, F. and Peres, N. M. R. and Novoselov, K. S. and Geim, A. K.},
  journal = {Rev. Mod. Phys.},
  volume = {81},
  issue = {1},
  pages = {109--162},
  numpages = {0},
  year = {2009},
  month = {Jan},
  publisher = {American Physical Society},
  doi = {10.1103/RevModPhys.81.109},
  url = {https://link.aps.org/doi/10.1103/RevModPhys.81.109}
}

@article{PhysRevB.102.144416,
  title = {Spin-orbit coupling and linear crossings of dipolar magnons in van der Waals antiferromagnets},
  author = {Liu, Jie and Wang, Lin and Shen, Ka},
  journal = {Phys. Rev. B},
  volume = {102},
  issue = {14},
  pages = {144416},
  numpages = {10},
  year = {2020},
  month = {Oct},
  publisher = {American Physical Society},
  doi = {10.1103/PhysRevB.102.144416},
  url = {https://link.aps.org/doi/10.1103/PhysRevB.102.144416}
}

@article{FLORES2022414188,
title = {Elementary excitations at anomalous interfaces: Dispersion relations from thermodynamics constraints},
journal = {Physica B: Condensed Matter},
volume = {644},
pages = {414188},
year = {2022},
issn = {0921-4526},
doi = {https://doi.org/10.1016/j.physb.2022.414188},
url = {https://www.sciencedirect.com/science/article/pii/S0921452622004835},
author = {J.C. Flores},
}

@article{PhysRevLett.35.1678,
  title = {Critical Behavior at the Onset of $\stackrel{\ensuremath{\rightarrow}}{\mathrm{k}}$-Space Instability on the $\ensuremath{\lambda}$ Line},
  author = {Hornreich, R. M. and Luban, Marshall and Shtrikman, S.},
  journal = {Phys. Rev. Lett.},
  volume = {35},
  issue = {25},
  pages = {1678--1681},
  numpages = {0},
  year = {1975},
  month = {Dec},
  publisher = {American Physical Society},
  doi = {10.1103/PhysRevLett.35.1678},
  url = {https://link.aps.org/doi/10.1103/PhysRevLett.35.1678}
}

@article{PhysRevB.45.13047,
  title = {Nearly antiferromagnetic Fermi liquids: An analytic Eliashberg approach},
  author = {Millis, A. J.},
  journal = {Phys. Rev. B},
  volume = {45},
  issue = {22},
  pages = {13047--13054},
  numpages = {0},
  year = {1992},
  month = {Jun},
  publisher = {American Physical Society},
  doi = {10.1103/PhysRevB.45.13047},
  url = {https://link.aps.org/doi/10.1103/PhysRevB.45.13047}
}

@article{PhysRevB.109.L020407,
  title = {Phase transition in the two-dimensional Heisenberg ferromagnet ${\mathrm{Fe}}_{3}{\mathrm{GeTe}}_{2}$ with long-range interaction},
  author = {Tiwari, Ankita and Ahn, Hyobin and Kumar, Birendra and Saini, Jyoti and Srivastava, Pawan Kumar and Singh, Budhi and Lee, Changgu and Ghosh, Subhasis},
  journal = {Phys. Rev. B},
  volume = {109},
  issue = {2},
  pages = {L020407},
  numpages = {6},
  year = {2024},
  month = {Jan},
  publisher = {American Physical Society},
  doi = {10.1103/PhysRevB.109.L020407},
  url = {https://link.aps.org/doi/10.1103/PhysRevB.109.L020407}
}

@article{PhysRevE.89.062120,
  title = {Relations between short-range and long-range Ising models},
  author = {Angelini, Maria Chiara and Parisi, Giorgio and Ricci-Tersenghi, Federico},
  journal = {Phys. Rev. E},
  volume = {89},
  issue = {6},
  pages = {062120},
  numpages = {11},
  year = {2014},
  month = {Jun},
  publisher = {American Physical Society},
  doi = {10.1103/PhysRevE.89.062120},
  url = {https://link.aps.org/doi/10.1103/PhysRevE.89.062120}
}

@article{caffarelli2006extension,
  title={An extension problem related to the fractional Laplacian},
  author={Caffarelli, Luis and Silvestre, Luis},
  journal={arXiv preprint math/0608640},
  year={2006}
}

@article{METZLER20001,
title = {The random walk's guide to anomalous diffusion: a fractional dynamics approach},
journal = {Physics Reports},
volume = {339},
number = {1},
pages = {1-77},
year = {2000},
issn = {0370-1573},
doi = {https://doi.org/10.1016/S0370-1573(00)00070-3},
url = {https://www.sciencedirect.com/science/article/pii/S0370157300000703},
author = {Ralf Metzler and Joseph Klafter}
}

@article{RevModPhys.49.435,
  title = {Theory of dynamic critical phenomena},
  author = {Hohenberg, P. C. and Halperin, B. I.},
  journal = {Rev. Mod. Phys.},
  volume = {49},
  issue = {3},
  pages = {435--479},
  numpages = {0},
  year = {1977},
  month = {Jul},
  publisher = {American Physical Society},
  doi = {10.1103/RevModPhys.49.435},
  url = {https://link.aps.org/doi/10.1103/RevModPhys.49.435}
}

@article{PhysRevE.62.3135,
  title = {Fractional quantum mechanics},
  author = {Laskin, Nick},
  journal = {Phys. Rev. E},
  volume = {62},
  issue = {3},
  pages = {3135--3145},
  numpages = {0},
  year = {2000},
  month = {Sep},
  publisher = {American Physical Society},
  doi = {10.1103/PhysRevE.62.3135},
  url = {https://link.aps.org/doi/10.1103/PhysRevE.62.3135}
}

@book{tauber2014critical,
  title={Critical Dynamics: A Field Theory Approach to Equilibrium and Non-Equilibrium Scaling Behavior},
  author={T{\"a}uber, U.C.},
  isbn={9781139867207},
  url={https://books.google.co.uk/books?id=hL4dAwAAQBAJ},
  year={2014},
  publisher={Cambridge University Press}
}

@book{paoletti2013deterministic,
  title={Deterministic abelian sandpile models and patterns},
  author={Paoletti, Guglielmo},
  year={2013},
  publisher={Springer Science \& Business Media}
}

@article{bhb96,

    author = {{Ben-Hur}, A and {Biham}, O},

    title = "{Universality in sandpile models}",

    journal = {{Phys. Rev. E}},

    year = 1996,

    volume = 53,

    pages = {R1317-R1320},

}

@article{chen2024correlation,
author = {Chen, Letian and Huynh, Hoai Nguyen and Pruessner, Gunnar},
title = {Correlation, crossover, and broken scaling in the Abelian Manna model},
journal = {Physical Review Research},
volume = {6},
pages = {013248},
year = {2024},
doi = {10.1103/PhysRevResearch.6.013248}
}

@article{chessa1999,

  title={Critical exponents in stochastic sandpile models},

  author={Chessa, Alessandro and Vespignani, Alessandro and Zapperi, Stefano},

  journal={Computer physics communications},

  volume={121},

  pages={299--302},

  year={1999},

  publisher={Elsevier}

}

@article{dhar2006theoretical,

  title={Theoretical studies of self-organized criticality},

  author={Dhar, D},

  journal={Physica A},

  volume={369},

  number={1},

  pages={29--70},

  year={2006},

  publisher={Elsevier}

}

@article{dickman2003,

  title={Avalanche exponents and corrections to scaling for a stochastic sandpile},

  author={Dickman, Ronald and Campelo, JMM},

  journal={Physical Review E},

  volume={67},

  number={6},

  pages={066111},

  year={2003},

  publisher={APS}

}

@article{drossel2000,

  title={Scaling behavior of the Abelian sandpile model},

  author={Drossel, Barbara},

  journal={Physical Review E},

  volume={61},

  number={3},

  pages={R2168},

  year={2000},

  publisher={APS}

}

@article{engsig2025fractals,

  author  = {Engsig, Marcus and Sneppen, Kim},

  title   = {Fractals in the Critical Attractor of the Classical Sandpile Model},

  journal = {Physical Review Letters},

  volume  = {134},

  number  = {18},

  pages   = {187201},

  year    = {2025},

  doi     = {10.1103/PhysRevLett.134.187201},

  publisher = {American Physical Society}

}

@article{markovic2014,

  title={Power laws and self-organized criticality in theory and nature},

  author={Markovi{\'c}, Dimitrije and Gros, Claudius},

  journal={Physics Reports},

  volume={536},

  number={2},

  pages={41--74},

  year={2014},

  publisher={Elsevier}

}

@article{mukherjee2023dynamic,
author = {Mukherjee, Anirban and Pradhan, Punyabrata},
title = {Dynamic correlations in the conserved Manna sandpile},
journal = {Physical Review E},
volume = {107},
number = {2},
pages = {024109},
year = {2023},
doi = {10.1103/PhysRevE.107.024109}
}

@article{sapozhnikov2024,

  title={Comparing prediction efficiency in the {BTW} and {Manna} sandpiles},

  author={Sapozhnikov, Denis and Shapoval, Alexander and Shnirman, Mikhail},

  journal={Scientific Reports},

  volume={14},

  number={1},

  pages={29259},

  year={2024},

  publisher={Nature Publishing Group UK London}

}

@article{shah2025,

  title={Prediction of Large Events in Directed Sandpiles},

  author={Shah, Dhruv},

  journal={Journal of Statistical Physics},

  volume={192},

  number={12},

  pages={164},

  year={2025},

  publisher={Springer}

}

@article{yadav2022,

  title={Finite-size scaling of critical avalanches},

  author={Yadav, Avinash Chand and Quadir, Abdul and Jafri, Haider Hasan},

  journal={Physical Review E},

  volume={106},

  number={1},

  pages={014148},

  year={2022},

  publisher={APS}

}

@article{zhang1989,

  title={Scaling theory of self-organized criticality},

  author={Zhang, Yi-Cheng},

  journal={Physical Review Letters},

  volume={63},

  number={5},

  pages={470},

  year={1989},

  publisher={APS}

}

@article{Shoja-Daliklidash_2026,
doi = {10.1088/1402-4896/ae54dd},
url = {https://doi.org/10.1088/1402-4896/ae54dd},
year = {2026},
month = {apr},
publisher = {IOP Publishing},
volume = {101},
number = {14},
pages = {145209},
author = {Shoja-Daliklidash, Abbas and Nattagh-Najafi, Morteza and Sepehri-Javan, Nasser},
title = {Mapping sandpiles to complex networks},
journal = {Physica Scripta}
}

@article{bak1987soc,
  title={Self-organized criticality: An explanation of 1/f noise},
  author={Bak, Per and Tang, Chao and Wiesenfeld, Kurt},
  journal={Physical Review Letters},
  volume={59},
  number={4},
  pages={381--384},
  year={1987}
}

@article{manna1991two,
  title={Two-state model of self-organized criticality},
  author={Manna, S. S.},
  journal={Journal of Physics A: Mathematical and General},
  volume={24},
  pages={L363--L369},
  year={1991}
}

@article{lubeck2004universal,
  title={Universal scaling behavior of non-equilibrium phase transitions},
  author={L{\"u}beck, S.},
  journal={International Journal of Modern Physics B},
  volume={18},
  pages={3977--4118},
  year={2004}
}

@article{dhar1990self,
  title={Self-organized critical state of sandpile automaton models},
  author={Dhar, Deepak},
  journal={Physical Review Letters},
  volume={64},
  pages={1613--1616},
  year={1990}
}

@book{christensen2005complexity,
  title={Complexity and Criticality},
  author={Christensen, Kim and Moloney, Nicholas R.},
  publisher={Imperial College Press},
  year={2005}
}

@article{albert2002statistical,
  title={Statistical mechanics of complex networks},
  author={Albert, R{\'e}ka and Barab{\'a}si, Albert-L{\'a}szl{\'o}},
  journal={Reviews of Modern Physics},
  volume={74},
  pages={47--97},
  year={2002}
}

@article{newman2006modularity,
  title={Modularity and community structure in networks},
  author={Newman, Mark EJ},
  journal={Proceedings of the national academy of sciences},
  volume={103},
  number={23},
  pages={8577--8582},
  year={2006},
  publisher={National Academy of Sciences}
}

@book{newman2010networks,
  title={Networks: An Introduction},
  author={Newman, M. E. J.},
  publisher={Oxford University Press},
  year={2010}
}

@article{lacasa2008visibility,
  title={From time series to complex networks: The visibility graph},
  author={Lacasa, Lucas et al.},
  journal={Proceedings of the National Academy of Sciences},
  volume={105},
  pages={4972--4975},
  year={2008}
}

@book{dorogovtsev2008critical,
  title={Critical phenomena in complex networks},
  author={Dorogovtsev, Sergey N.},
  publisher={Oxford University Press},
  year={2008}
}

@article{olami1992earthquake,
  title={Self-organized criticality in a continuous, nonconservative cellular automaton modeling earthquakes},
  author={Olami, Zeev and Feder, Hans J. S. and Christensen, Kim},
  journal={Physical Review Letters},
  volume={68},
  pages={1244--1247},
  year={1992}
}

@article{drossel1992forest,
  title={Self-organized critical forest-fire model},
  author={Drossel, Barbara and Schwabl, Franz},
  journal={Physical Review Letters},
  volume={69},
  pages={1629--1632},
  year={1992}
}

\end{document}